%% file: draft2026-11.tex
\documentclass[11pt]{article}
\usepackage[utf8]{inputenc}
\usepackage[a4paper, total={6in, 8in}]{geometry}
\usepackage{parskip}
\usepackage{setspace}

\usepackage{csvsimple}
\usepackage{amssymb}
\usepackage{fullpage}
\usepackage{enumerate}
\usepackage{amsthm}
\usepackage{amsmath,amssymb}
\usepackage{mathtools}
\usepackage[scr=boondox]{mathalfa}
\usepackage{graphics,graphicx}
\usepackage{subcaption}
\usepackage{booktabs}
\usepackage{multirow}
\usepackage{multicol}
\usepackage{fancyhdr}
\usepackage{textcomp}
\usepackage{setspace}
\usepackage{amsfonts}
\usepackage{upgreek}
\usepackage{dsfont}
\usepackage{natbib}
\usepackage{xr-hyper}
\usepackage{hyperref}
\usepackage{xurl}
\usepackage{pdflscape}
\usepackage{tikz}
\usepackage{array}
\usepackage{float}
\usepackage{dsfont}
\usepackage{booktabs} %
\usepackage[ruled]{algorithm2e} %

\SetAlFnt{\small}
\SetAlCapFnt{\small}
\SetAlCapNameFnt{\small}
\SetAlCapHSkip{0pt}
\IncMargin{-\parindent}
\usepackage{arydshln}

\makeatletter
\newcommand*{\addFileDependency}[1]{%
  \typeout{(#1)}\@addtofilelist{#1}%
  \IfFileExists{#1}{}{\typeout{No file #1.}}}
\makeatother
\newcommand*{\myexternaldocument}[1]{%
  \externaldocument{#1}%
  \addFileDependency{#1.tex}%
  \addFileDependency{#1.aux}}

\myexternaldocument{online_appendix}

\newcommand{\E}{\mathbb{E}}
\newcommand{\e}{\varepsilon}

\title{What Prevents Health Insurance Take-up? Quantifying Frictions and Policy Responses\thanks{We thank Liran Einav, Amy Finkelstein, Ashley Swanson, Pietro Tebaldi, and seminar participants at Cambridge University, Emory, Hebrew University, LSE, MIT, Northwestern, Oxford University,  Princeton, Stanford, Tel Aviv University, Toulouse School of Economics, UC Berkeley, UCLA, the University of British Columbia, the University of Pennsylvania, the University of St. Andrews, the University of Toronto,  the University of Victoria, UT-Austin, Yale, and the 2025 IIOC, Fall 2026 NBER Economics of Health Program Meeting, and 2026 SITE Market Failures and Public Policy conferences for comments; Benjamin Vatter, Fernando Pereira Cordeiro, Anran Li, and Russ Yoon for excellent research assistance; and Ray Kuntz and Emma Evans at the Agency for Healthcare Research and 
Quality for their help with the MEPS data. We gratefully acknowledge financial support from NSF grant SES-1758201.}}

\author{Soheil Ghili\thanks{Yale University; Email Address: soheil.ghili@yale.edu}, Igal Hendel\thanks{Northwestern University; Email Address: igal@northwestern.edu}, Michael R.\ Sullivan\thanks{University of British Columbia; Email Address: michael.sullivan@sauder.ubc.ca}, Michael D. Whinston\thanks{Massachusetts Institute of Technology; Email Address: whinston@mit.edu}}

\date{\today}

\input{presentation_exhibits_postVA3/paper_numbers.tex}

\begin{document}

\maketitle

\onehalfspacing

 \vspace{1cm}

\begin{center}
Click \href{https://m-r-sullivan.github.io/assets/papers/what_prevents_takeup_OA.pdf}{\textcolor{blue}{here}} for the Online Appendix.
\end{center}

 \vspace{1cm}

\begin{abstract}

\normalsize

\noindent

\noindent
Participation in the Affordable Care Act health insurance exchanges is low despite generous subsidies. Using MEPS data, we estimate an equilibrium model to evaluate three impediments to take-up: uncompensated care, adverse selection, and myopia. We find that the uninsured pay for only \OOPRatioMeanUnins\% of their care. Eliminating uncompensated care would raise participation more than eliminating either other impediment, from \PartBase\% to \PartNoUC\%. The model replicates enrollment growth under the 2021--2025 enhanced subsidies, which raised welfare by \$\TotalWelfEnh{} per consumer annually. Replacing uncompensated care with public insurance of equal actuarial value would unravel the exchanges and raise welfare only modestly.

\end{abstract}

\clearpage\newpage

\section{Introduction}

At the time of the Affordable Care Act's (ACA) passage in 2010, about 50 million Americans were not covered by comprehensive health insurance \citep{Rae2021}. The ACA included several measures intended to expand coverage. The most prominent measures were the expansion of Medicaid, a public program providing insurance for low-income Americans, and the creation of health insurance exchanges intended to serve those without coverage but with incomes too high to qualify for Medicaid. The exchanges are organized platforms on which private insurers list plans that adhere to regulated plan features, key among which is the ``community rating'' that bans pricing based on pre-existing health conditions. The ACA stipulates generous premium subsidies and initially featured a penalty for failure to purchase insurance called  the individual mandate; this penalty was as high as 2.5\% of household income above the tax-filing threshold. Lawmakers enacted the individual mandate with the goal of preventing the market from unraveling due to adverse selection.\footnote{Community rating creates adverse selection because it bars insurers from pricing on observable health
  conditions \citep{handel2015equilibria}.} Despite these inducements, about 25 million Americans remain uninsured more than 15 years after the passage of the ACA.\footnote{See \url{https://www.kff.org/uninsured/issue-brief/key-facts-about-the-uninsured-population/}.}

Middling take-up of ACA exchange insurance suggests the presence of major impediments to participation. The literature has traditionally focused on adverse selection as the central impediment to widespread participation in insurance markets. Yet, many consumers---including those with significant medical expenses---decline highly subsidized exchange insurance. A standard model of insurance choice with risk-averse consumers and correct beliefs about medical expenses struggles to rationalize such low participation, even with adverse selection. 

In this paper, we examine the causes of low participation in the ACA exchanges and, in light of our findings, the effects of policies that could increase it. One possible cause is informational and behavioral frictions: consumers may underweight future out-of-pocket expenses relative to premiums, face hassle costs in enrolling, lack information about their coverage options, or oppose the ACA on ideological grounds. Another is \textit{uncompensated care}: uninsured consumers often do not pay their  medical bills in full. Hospitals provide charity care and write off unpaid bills as bad debt, charities and state and local programs cover some expenses, and consumers may declare or threaten bankruptcy. Because the uninsured are thus partially protected against medical expenses, they
 have less to gain from purchasing insurance.

The literature has discussed each of these explanations but has not assessed their relative importance for exchange participation. We run a ``horse race'' among them to see which are most influential.
  
To do so, we develop and estimate a model of exchanges that augments that of \citet{handel2015equilibria} to incorporate these frictions. As a first step, we use the Medical Expenditure Panel Survey (MEPS) to  quantify the uncompensated care that an uninsured individual can expect to receive as a function of their medical needs. MEPS reports payments for medical services by \textit{type of payer} (e.g., out-of-pocket, insurance, or government program) and \textit{by medical event} (e.g., a particular inpatient stay or emergency room visit), thus permitting the separate measurement of two forms of uncompensated care. The first, which we call \textit{charitable care}, encompasses payments for medical services made by entities other than the patient or an insurer (e.g., charities or government programs); the second, which we call \textit{true uncompensated care}, comprises non-recouped  expenses that are implicitly borne by providers. Whereas the former is recorded directly in our data, we infer the latter. To do so, we estimate  the gap between payments received by providers from treating an insured consumer and those  received from treating an uninsured one conditional on the consumer's medical utilization. 

Averaging across all levels of utilization, the uninsured pay for only \OOPRatioMeanUnins\% of their medical utilization, compared with \OOPRatioMeanIns\% for the insured, a finding consistent with previous estimates. For consumers with the greatest medical needs, for whom insurance is most valuable, the uninsured and the insured pay similar shares on average, although the uninsured face much greater variance. Given how little of their care the uninsured pay for, the puzzle may be less why exchange participation is low than why it is not even lower.

We then build and estimate a model in which risk-averse consumers choose between exchange insurance and uninsurance. Three features of MEPS make this possible. First, its information on diagnoses and demographics allows us to estimate the distributions of out-of-pocket expenses that an individual would face if insured and if uninsured, conditional on their observable health status. Second, it records not only whether an individual is insured but also the \emph{type} of insurance they hold, so we can identify the consumers eligible for the ACA exchanges and their insurance choices. Third, it reports income, which together with data on premiums gives the price of insurance that each consumer faces net of subsidies and mandate penalties.

The model incorporates the various types of frictions discussed above. First, we include the effects of uncompensated care through the distributions of insured and uninsured out-of-pocket expenses that we estimate from MEPS. Second, we allow the consumers in our model to possibly be ``myopic'' in the manner identified by  \citet{abaluck2011choice,abaluck2016evolving}.\footnote{This ``myopia'' could result from behavioral biases, or instead reflect financial constraints that make consumers more concerned about immediate payments than about future ones.}  Third, we allow consumers to have non-pecuniary preferences for or against being insured that may reflect political opposition or other factors. Finally, detailed diagnostics and demographic information in MEPS enable us to identify consumer health types and incorporate adverse selection.

With the estimated model in hand, we compute the extent to which each impediment depresses participation, with the aim of determining which are most important (the ``horse race''). 
 We find that uncompensated care is a first-order impediment to take-up: within the ACA's community-rating regime it is the largest of the frictions we consider. Under the baseline regime with status quo regulations (premium subsidies but no individual mandate), the model predicts a \PartBase\% participation rate among the exchange-eligible population. We estimate that participation would increase to \PartNoUC\% upon the elimination of  uncompensated care---i.e., if the uninsured were responsible for the full cost of the care they receive. Based on our estimates, myopia plays an important but more modest role: if consumers were to weight out-of-pocket payments dollar-for-dollar with premiums when deciding whether to buy insurance,  participation would be \PartNoMyopia\%. We also find that eliminating the adverse selection due to community rating would have an effect on participation between those two, increasing it to \PartBaseRP\%. Furthermore, the estimates imply non-pecuniary preferences for insurance that average \$\ZMeanEst{} per year; these preferences, which help rationalize take-up of insurance despite uncompensated care, likely reflect the costs of obtaining uncompensated care and the higher quality of medical care available to the insured.

We additionally use our model to quantify the effects of policies intended to raise exchange participation. Premium subsidies at their current level prove much more effective than the mandate penalty was prior to its elimination in 2019. Absent subsidies, the exchange would unravel to zero participation, as willingness to pay for insurance is below the cost of insuring nearly any share of the population. The mandate penalty, by contrast, raised participation by only \EffectMandate\ percentage points, a finding consistent with the fact that exchange participation did not significantly fall with the mandate's repeal in 2019.

Having characterized the participation effects of frictions and inducement policies, we examine the impact of two policies that could be used to expand coverage. First, we study the enhanced subsidies that were in effect from 2021 to 2025. The model closely matches the approximate doubling of participation between 2019 and 2024. The enhanced subsidies raise consumer welfare by \$\ConsWelfEnh\ per exchange-eligible consumer per year. Although the government deficit increases by \$\GovIncreaseEnh\ per consumer per year, insurer profit rises by \$\ProfitIncreaseEnh\ and uncompensated care costs fall by \$\UCFallEnh. Thus, each dollar of additional government expenditure on subsidies reduces uncompensated care costs by \$\UCPerSubsidyDollarEnh. Overall, the enhanced subsidies raise aggregate welfare by \$\TotalWelfEnh\ per exchange-eligible consumer per year. It would take a marginal cost of public funds (net of the dollar raised) above \CostOfFundsEnh\% for the enhanced subsidies to reduce aggregate welfare.

In our second exercise we consider the effects of replacing the current uncompensated care regime with government-provided formal insurance. This formal government-provided insurance has the same  actuarial value as current uncompensated care but is more certain and has the same non-pecuniary benefits/costs as exchange insurance. We find that if such a policy were provided to consumers, participation in the exchanges (which offer a greater level of coverage) would totally unravel. Thus, while the currently uninsured would benefit, many of the currently insured would be harmed. Overall, however, annual consumer welfare would increase by \$\ConsWelfFormalUC{} per capita, while annual aggregate welfare per capita would increase more modestly, by \$\TotalWelfFormalUC. Even small costs of raising government funds or of providing additional medical services would turn the aggregate welfare effect negative.

The remainder of the paper is organized as follows: Section \ref{sec:data} describes the data, and Section \ref{sec:UC} documents uncompensated care patterns in MEPS. Section \ref{sec:ACA features} outlines relevant features of the ACA exchanges.  Sections \ref{sec: model} and \ref{sec:estimation} present the model, estimation method, and estimates. Section \ref{sec: participation analysis} compares frictions and evaluates subsidies and the mandate. Section \ref{sec: policy analysis} examines the 2021--2025 subsidy expansion and formalizing uncompensated care through government-provided insurance. Section \ref{sec:conclusion} concludes.

\subsection{Relation to the literature}

Our paper relates to various strands of research on health insurance markets. To begin, our model of an insurance exchange incorporating adverse selection builds on prior theoretical and empirical work including \citet{akerlof1978market}, \citet{EFC2010}, \citet{handel2015equilibria}, and \citet{azevedo2017perfect}.\footnote{In Online Appendix \ref{appendix: moral hazard } we also incorporate consumer moral hazard into our model. Previous papers studying moral hazard in health insurance markets include \citet{cardon2001asymmetric} and \citet{einav2013selection}. \citet{EF2018} survey the literature.}

Other strands of literature study distinct impediments to insurance take-up. Several studies use experiments to assess informational/behavioral frictions. These include \citet{Goldin2019}, who study randomized IRS letters informing individuals about coverage options, and \citet{Domurat2021} and \citet{Myerson2022}, who study randomized letters and telephone outreach by California's insurance exchange. Each finds that its intervention modestly increased enrollment. Other work points to inertia and hassle costs: \citet{ShepardWagner2022} and \citet{McIntyre2021} show that automatic enrollment raises coverage, and \citet{Drake2022} find that enrollment falls sharply when the premium rises from zero to a single dollar.
Politically motivated distaste for the ACA exchanges could also depress participation \citep{bursztyn2025polarisation}.

The informational/behavioral friction on which we focus is myopia, the umbrella term that we use to describe consumers' underweighting of out-of-pocket payments relative to insurance premiums when choosing whether to purchase coverage. \citet{abaluck2011choice,abaluck2016evolving}  identify myopia in the context of prescription drug plan choice in Medicare Part D. Like them, we use a revealed preference approach linking consumers' insurance choice and medical risk.  We also capture other informational/behavioral frictions by specifying consumer tastes for insurance as a function of year, income, and region, variables that may influence their level of information about or behavior towards exchange participation. 

Another literature has focused on uncompensated care as an explanation for low insurance take-up. \citet{Mahoney2015} considers bankruptcy as a means of escaping medical debt and documents a relationship between the cost of bankruptcy, which varies across states and individuals, and insurance take-up. \citet{finkelstein2019subsidizing} find that, in the context of the Massachusetts exchanges, many low-income individuals' willingness to pay for health insurance falls below the costs of providing them with coverage; they argue that the gap likely owes to uncompensated care. In doing so, they refer to prior findings in the literature suggesting that uninsured individuals pay 20--35\% of their costs of care (including 20\% in the Oregon Health Insurance Experiment). \citet{kff2014uncompensated} found that, in 2013, out-of-pocket payments were 23\% of expenses for uninsured individuals \citep[see also][]{Finkelstein2018}.

We contribute to this literature by measuring uncompensated care in detail and by incorporating it into an equilibrium model of exchange participation that also accounts for adverse selection and other frictions. Our use of MEPS to measure uncompensated care follows \citet{Mahoney2015}, who compares out-of-pocket payments by the insured and uninsured across the distribution of medical charges (his Figure 1, Panels A and B) and notes that uninsurance resembles catastrophic insurance. We build on this analysis in three ways. First, we measure out-of-pocket payments relative to utilization, valued at the payments that providers receive for treating the insured, rather than relative to charges. Second, we separate uncompensated care into charitable care, paid by parties other than the patient, and true uncompensated care, the shortfall in providers' receipts relative to treating an insured patient with the same utilization. Third, we estimate the variance of out-of-pocket payments across uninsured individuals, conditional on utilization and income, which matters for the value of insurance to risk-averse consumers.

Other work examining uncompensated care includes \citet{Camilleri2018}, who estimates the effects of Medicaid expansion on uncompensated care, and \citet{gruber2007much}, who, like us, measure true uncompensated care as the shortfall in payments from the uninsured relative to the insured for comparable treatment. Using billing records for office-based physicians, they find that physicians earned more from uninsured patients than from insured ones; our finding of substantial true uncompensated care may reflect our broader scope, which includes hospital and emergency care. \citet{li2026cost} study hospitals' provision of free care to the uninsured, examining its supply side and complementing our focus on consumers' demand for it, and \citet{moran2024safety} studies the uncompensated care provided by Federally Qualified Health Centers.

Our paper also adds to a literature studying policies that encourage participation in health insurance exchanges. This literature has focused on the individual mandate penalty and premium subsidies, finding that the mandate accomplished relatively little whereas subsidies are more effective in encouraging take-up \citep{Frean2017, Saltzman2019, Saltzman2021, tebaldi2025}. We arrive at the same conclusion. Our contributions to this literature are threefold. First, we quantify the effects of the 2021--2025 subsidy enhancement on participation and welfare, with a model that replicates the observed doubling of enrollment. Second, we characterize how subsidies and the mandate interact with the impediments we study, especially uncompensated care. Third, we compare these policies with an alternative that expands coverage by replacing the implicit coverage of uncompensated care with government-provided insurance.

Our counterfactual analysis of formalizing uncompensated care also relates to the literature on the effects of allowing consumers to choose from a menu of health insurance contracts. The most closely related paper is \citet{marone2022vertical}, who show that allowing choice may reduce welfare. Similarly, we find little gain from providing lower-benefit formal insurance because adverse selection then unravels the market for better insurance.\footnote{On menu design, see also \citet{ho2023health}.}

Last, our paper relates to the literature on health insurance choice models, which generally takes one of two approaches. The first assumes that consumers are expected utility maximizers and specifies both their utility index (e.g., constant absolute risk aversion or constant relative risk aversion) and the distribution of health risk they face \citep{cardon2001asymmetric,einav2013selection,handel2015equilibria,ghili2024optimal}. The second estimates a discrete choice model (DCM) of plan demand, in which preferences over plans are specified directly rather than derived from preferences over risk \citep[e.g.,][]{tebaldi2023,tebaldi2025}. The second approach is well suited to analyzing changes in the set of plans available to consumers. It does not, however, permit analysis of changes in the distribution of health risk that consumers face, because the preference parameters of a DCM combine consumers' perceptions of that distribution with their preferences over it. Our counterfactuals change the risk that consumers face when uninsured, both as it is and as they perceive it, by eliminating uncompensated care and myopia. We therefore follow the first approach. We depart from its usual implementations in the treatment of the uninsured: rather than normalizing the value of remaining uninsured, we model uninsurance as leading to an out-of-pocket schedule determined by uncompensated care that may be misperceived by consumers.

\section{Data}\label{sec:data}

In this section, we describe the data sources that we use in our analysis.

\subsection{MEPS}\label{subsec:dataMEPS}

 MEPS is a panel of US households administered by the Agency for Healthcare Research and Quality (AHRQ) that is intended to be representative  of the civilian non-institutionalized population of the US.  MEPS panelists are drawn from households responding to the National Health  Interview Survey (NHIS) of the National Center for Health Statistics,  which chooses households to participate in the NHIS by drawing from a database of US residential addresses.

 A new MEPS panel begins each year, and AHRQ tracks the constituent panelists over a two-year period. Each panelist's two-year tenure in MEPS is subdivided into five rounds, each of which ends with an interview conducted by MEPS administrators.
 MEPS compensates its respondents with \$50 per completed interview.
 In addition to interviewing panelists in the ``Household Component'' of the survey, MEPS interviews medical providers in the ``Medical Provider Component'' to obtain information on medical visits, medical payments and their sources, and panelist medical conditions.

MEPS offers several datasets containing distinct types of information on panelists. We use MEPS data from 2014 to 2019 on panelist demographics including income, family size, and census region; insurance status; medical conditions applying to each panelist in the form of three-digit International Classification of Diseases (ICD) codes; and medical events.\footnote{MEPS records medical events of the following types: outpatient, inpatient, emergency room, office-based, and dental visits, home health care services, pharmaceutical prescriptions, and other medical items and services (e.g., ambulance services). For each event, it reports characteristics (e.g., procedures administered or quantities dispensed) and payments received by providers by source. We exclude dental services, which are typically covered by specialized dental insurance rather than by comprehensive plans of the sort offered on the ACA exchanges.}
    
    The key information in MEPS that enables us to measure uncompensated care is that expenses are reported by payer, such as the individual, an insurance company, or a government program. This allows us to observe the share of total expenses (the amounts received by providers) that is paid by a consumer---the consumer's ``out-of-pocket'' (OOP) expenses.\footnote{In no part of our analysis do we use the ``charges''
    variables provided by MEPS, which may refer to list prices or billed amounts rather than
    actually exchanged dollars.}
    The distributions of OOPs that a consumer faces given their health status when insured versus when uninsured represent the risks faced by the individual as a consequence of their insurance decision.           
    
    MEPS includes panelist-level weights that are recommended for use in cross-panelist analyses. We use these weights in all of our panelist-level analysis.

\subsection{Premiums data}
We use data from the Kaiser Family Foundation (KFF) on premiums by state for insurance plans
offered on the ACA exchanges. In particular, we use their data on premiums for the
second-lowest-cost Silver plan available in the state for a 40-year-old non-smoker. The Silver tier of insurance
was the most popular tier during the sample period in large part because only Silver plans were
eligible for income-based cost-sharing reductions (see Section \ref{sec:CSRs}).\footnote{In the 2017 open enrollment period, 71\% of consumers chose a Silver tier plan. See \url{https://www.cms.gov/newsroom/fact-sheets/health-insurance-marketplaces-2017-open-enrollment-period-final-enrollment-report-november-1-2016}.}
Given that the publicly available MEPS data report panelists' census regions but  lack state identifiers, we aggregate the KFF state-level premiums to the census region level: for each year, we compute average state-level premiums within each census region, weighting states by their populations. We then set the pre-subsidy premium faced by a 40-year-old consumer to the average premium for their region/year pair. To obtain premiums for other ages, we apply the ACA age schedule (Section \ref{sec:commrating}). Given that (as we describe below) premium subsidies depend on income, we use information on premiums and consumers' income to compute the post-subsidy premium that each individual in the sample faced. 

\section{Uncompensated care}\label{sec:UC}

The possibility that the uninsured do not pay the full cost of their medical care---what the literature calls \textit{uncompensated care}\footnote{See, e.g., \citet{hadley2008covering}, \citet{coughlin2014uncompensated}, \citet{dranove2016uncompensated}, \citet{garthwaite2018hospitals}, and \citet{finkelstein2019subsidizing}.}---provides one explanation for low consumer willingness to pay for insurance. MEPS allows us to quantify two components of uncompensated care. First, it measures directly the share of consumers' total expenses that are covered by insurance, OOPs, and other payers. We call payments made by these other payers \textit{charitable care}. Second, MEPS includes data on total payments received for medical services along with detailed information on characteristics of these services and the patients receiving these services. This information allows us to assess the extent to which medical providers receive greater payments from insured consumers, which would indicate implicit subsidization of uninsured consumers by medical providers. We call this implicit subsidization \textit{true uncompensated care}.

\subsection{Charitable care}

\begin{figure}
    \caption{Sources of payments for medical services
     (2014--2019)}\label{fig:paymentsources}
    \begin{subfigure}{0.5\textwidth}
        \caption{Uninsured}
        \centering
        \includegraphics[width=0.7\textwidth]{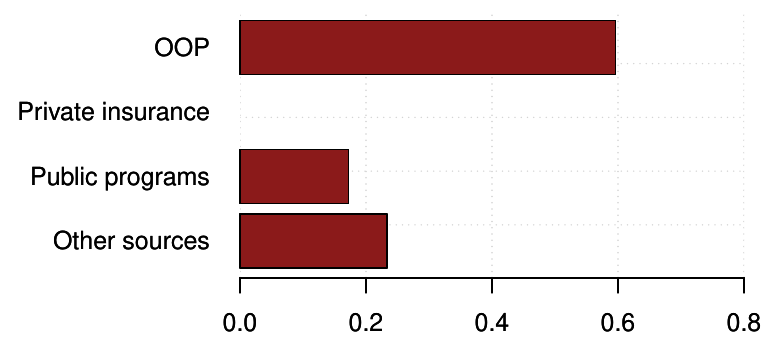}
    \end{subfigure}
    \begin{subfigure}{0.5\textwidth}
        \caption{Exchange insured}
        \centering
        \includegraphics[width=0.7\textwidth]{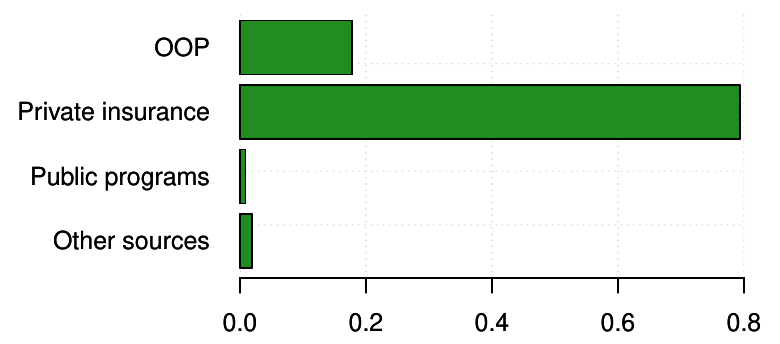}
    \end{subfigure}

  \medskip
  \footnotesize

  Notes: Each panel reports the share of total payments to providers by payer, pooling 2014--2019. Public
  programs comprise state/local programs (\StateLocalShareUninsured\% of payments for the uninsured),
  Medicaid payments for unenrolled panelists  (\OtherPublicShareUninsured\%), other federal
  programs (\OtherFederalShareUninsured\%), and workers' compensation (\WorkCompShareUninsured\%); together they account for less than 1\% of payments for the exchange insured. Other sources include automobile, homeowner's, and liability insurance as well as miscellaneous and unknown sources.
\end{figure}

We quantify the extent of charitable care by decomposing medical payments by payer. MEPS classifies payments made by various payers, which we group into four categories: panelists themselves (i.e., OOPs), private insurance, public programs, and other sources. Public programs comprise state/local programs (which include community and neighborhood clinics, state and local health departments, and various state programs), other federal programs (which include the Indian Health Service, military treatment facilities, and other care provided by the federal government), Medicaid payments for unenrolled panelists, and workers' compensation. \footnote{State and local programs take several forms, including county indigent care programs and public hospital districts (as in California and Texas), direct state payments to providers (as under the Massachusetts Health Safety Net), and condition-specific programs (e.g., state AIDS Drug Assistance Programs). Medicaid payments for non-enrolled panelists may arise when a provider presumes a patient eligible and later bills Medicaid, or when respondents confuse Medicaid with other state and local programs.} Other sources include automobile, homeowner's, and liability insurance as well as miscellaneous and unknown sources. Figure \ref{fig:paymentsources} plots the share of medical payments received by providers across these categories, separately for the uninsured and the exchange insured. The figure shows that \OOPShareUninsured\% of the payments to providers for uninsured consumers are OOPs, with charitable care accounting for the remainder: public programs pay \PublicShareUninsured\% and other sources pay \OtherShareUninsured\%. In contrast, insurance payments constitute \InsShareExchange\% of insured individuals' total expenses, with OOPs comprising the overwhelming majority of other payments. Although the uninsured pay a larger share of total expenses than do the insured, they are far from covering the total.

Next, we assess the relationship between an individual's total expenses and the amount of charitable care received. This relationship is critical for the insurance value of charitable care and thus
consumers' willingness to pay for formal insurance. Charitable care, for example, would provide greater insurance value if  it disproportionately covered large expenses.

Figure \ref{fig:UC_IQR} shows this relationship. Restricting to panelist-years in which the individual was uninsured all year and had positive total expenses, we sort these panelist-years into deciles of total expenses and summarize the distribution of the charitable-care share of expenses  within each decile.
The figure shows that charitable care represents a larger source of payments for uninsured panelists with higher expenses, especially in the top decile. It also indicates a large degree of cross-panelist variation in access to charitable care conditional on their total expenses.

\subsection{True uncompensated care} \label{sec:true uncompensated care}

 True uncompensated care is the shortfall between what providers receive for treating an uninsured patient and what they would have received for providing the same services to an insured patient.\footnote{The health economics literature distinguishes \textit{charity care}, which is care provided for free or at a reduced price, from \textit{bad debt}, which is care provided with the expectation of a payment that is never received. Our true uncompensated care corresponds to the sum of the two, which providers do not clearly separate in practice given that they often reclassify bad debt as charity care \textit{ex post} \citep{beck2021strategic}. It is distinct from what we call charitable care, which consists of payments that providers do receive from parties other than the patient.} Providers supply such care in part because the law requires or encourages it. The Emergency Medical Treatment and Labor Act of 1986 obliges hospitals with emergency departments to screen and stabilize patients regardless of their ability to pay.  Non-profit hospitals are also expected to provide community benefits, among them charity care, in return for their tax-exempt status, although the IRS sets no minimum level of charity care. They must also maintain a public financial assistance policy, a requirement that the IRS enforces mainly through corrective action \citep{li2026cost}.  Public funds partly reimburse providers for this care. The Medicaid and Medicare Disproportionate Share Hospital programs direct funds to hospitals that serve many low-income patients, for the latter program in proportion to the uncompensated care a hospital provides. Because these funds are not payments for particular medical events, they do not appear among the payments recorded in MEPS, and the care that they finance is included in our true uncompensated care measure. In addition, other providers may accept less from the uninsured, in some cases because of actual or threatened bankruptcy.

 To measure true uncompensated care, we first construct a measure of utilization that values each panelist's medical events at the amounts providers receive when treating the insured. 
We use the data to map observed medical events in a year into predicted payments to providers when the treated consumer is insured.   Specifically, we estimate using nonlinear least squares the following model on a sample of panelist-years in 2014--2019 for which the panelist was insured for the entire year (even if under a non-exchange plan), had an income of at least 138\% of the FPL, and was between ages 25 and 64:
     \begin{equation*}
         \text{TOT}_{jt} = e^{\theta^m_t + \eta^m_{\text{region}(j)}}(x_{jt}'\beta^m + u_{jt}),
    \end{equation*}
    where $j$ indicates a panelist, $t$ indicates year, $\text{TOT}_{jt}$ are total payments to providers 
    (excluding dental expenses) and $\text{region}(j)$ is panelist $j$'s census region. The vector $x_{jt}$ consists of the number of medical events in each of seven categories (inpatient, outpatient, emergency room, office-based, prescription fills, home health, and other) together with the total visit count, counts of selected procedures performed at those events (surgeries, MRIs, anesthesia administrations, and deliveries), and the number of 
 inpatient nights. The counts of inpatient, outpatient, and emergency room events, of prescription fills, and of surgeries are interacted with indicators for four age groups (25--34, 35--44, 45--54, and 55--64), so that the  payment associated with each may differ by age; the coefficients on the remaining components of $x_{jt}$ are common across ages.
    
  Having estimated the mapping from medical events into payments on the sample of insureds, we generate our \textit{utilization measure} $m_{jt}$. We do so by entering medical events for each panelist into the estimated mapping: 
    \[
        m_{jt} \coloneqq  e^{\hat\theta^m_t + \hat\eta^m_{\text{region}(j)}} \times x_{jt}'\hat\beta^m.
    \]
True uncompensated care is then the gap between $m_{jt}$ and the total payments $\text{TOT}_{jt}$ received by providers for treating an uninsured panelist $j$.

The magnitude of true uncompensated care that we find is similar to that reported by hospitals. Medicare-certified hospitals report the cost of care for which they were not paid, including both care provided as charity and bad debt, in cost reports filed with the Centers for Medicare \& Medicaid Services. These reports imply uncompensated care costs averaging \$\UCCostReportsBn\ billion per year in 2015--2019, whereas our estimates imply that shortfalls in provider payments for care delivered to the  uninsured averaged \$\UCTrueAggBn\ billion per year (both in 2019 dollars).\footnote{We convert both series to 2019 dollars using the medical care component of the Consumer Price Index for All Urban Consumers. The two figures differ somewhat in coverage. The cost reports cover hospitals only, value care at cost, and include unpaid bills of insured patients, whereas our figure covers all providers and uninsured patients of all ages and incomes, and values care at the amounts paid on behalf of the insured.}

\begin{figure}
    \begin{minipage}[b]{0.48\textwidth}
        \caption{Charitable care as share of total expenses among the uninsured}\label{fig:UC_IQR}
    \end{minipage}\hfill
    \begin{minipage}[b]{0.48\textwidth}
        \caption{Decomposition of utilization for the uninsured}\label{fig:utilization shares for uninsured}
    \end{minipage}

    \smallskip

    \includegraphics[width=0.48\textwidth]{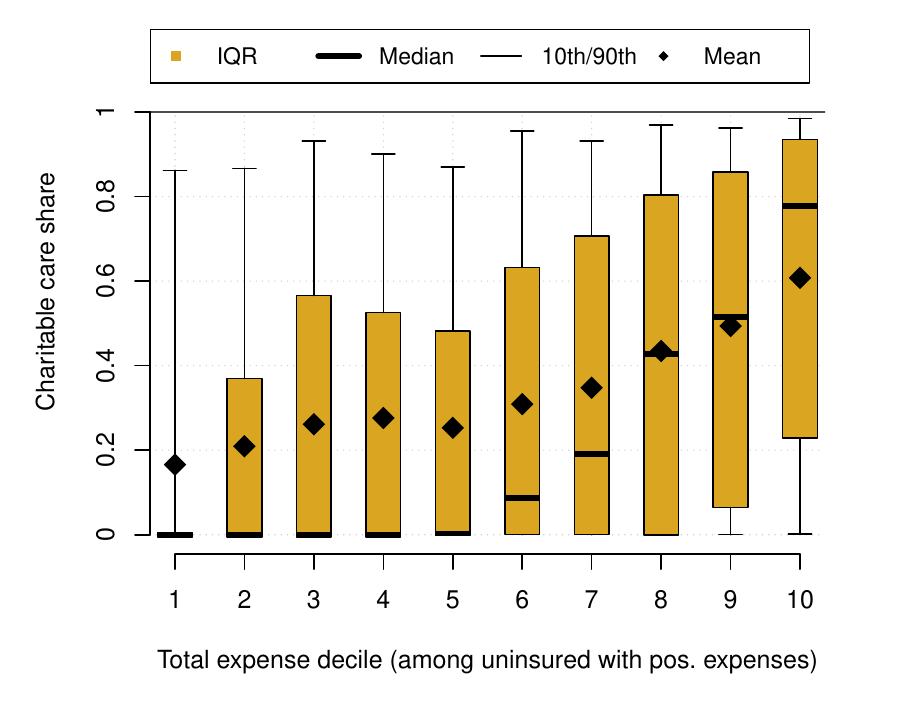}\hfill
    \includegraphics[width=0.48\textwidth]{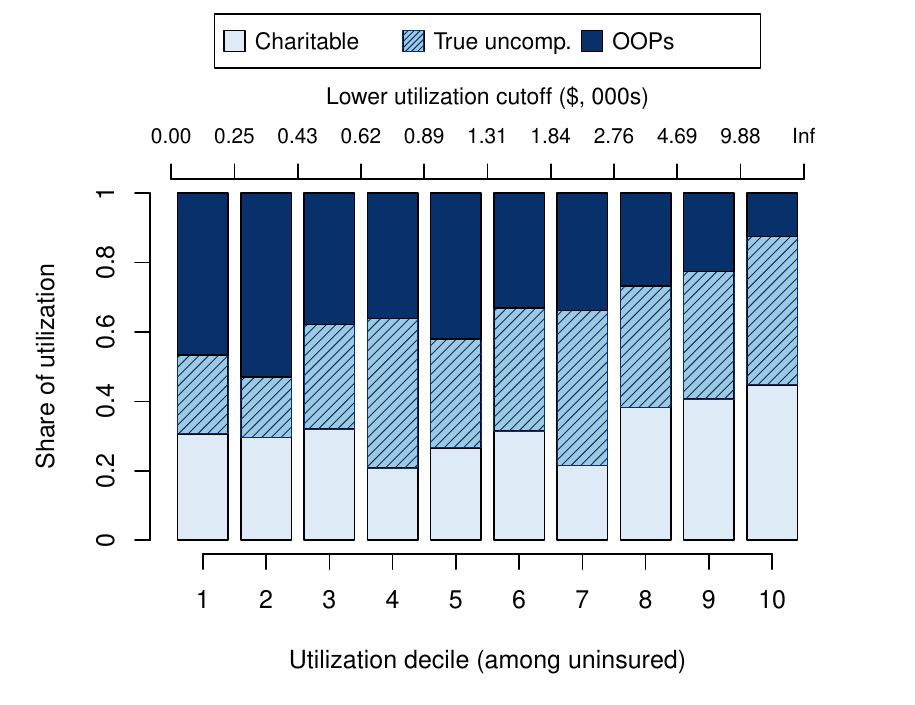}

    \smallskip

    \begin{minipage}[t]{0.48\textwidth}
        \footnotesize
Notes: The figure plots the distribution of charitable care as a share of total payments to providers, by decile of total expenses. Boxes indicate the interquartile range (IQR), and whiskers denote the 10th and 90th percentiles. The sample includes panelists uninsured for the entire year with positive total expenses.
    \end{minipage}\hfill
    \begin{minipage}[t]{0.48\textwidth}
        \footnotesize
Notes: Each bar reports aggregate OOPs, charitable care, and true uncompensated care within a utilization decile as shares of the decile's aggregate utilization. The sample pools 2014--2019 and includes exchange-eligible panelists uninsured for the entire year with positive expenses. Cutoffs are in 2019 dollars.
    \end{minipage}
\end{figure}

Figure \ref{fig:utilization shares for uninsured} shows, for each decile of utilization, the share of utilization dollars accounted for by charitable care, true uncompensated care, and OOPs respectively.
The figure shows that OOPs represent about \OOPShareUtilDecileOne\% of utilization in the lowest decile of utilization, but only \OOPShareUtilDecileTen\% of utilization in the highest.   Overall, charitable care represents \UCCharityShare\% of all uncompensated care: averaged over the entire uninsured population, charitable care amounts to \$\UCCharityMean{} per panelist-year versus \$\UCTrueMean{} of true uncompensated care.\footnote{Roughly half of uninsured panelist-years record no medical expenses at all and so receive neither form of uncompensated care. These means are taken over the entire uninsured population. Among panelist-years with positive expenses, the corresponding means are \$\UCCharityMeanPos{} and \$\UCTrueMeanPos.}

\begin{figure}[t]
  \caption{Out-of-pocket payments as a share of utilization, by utilization decile}
  \label{fig:oop_util_ratios}
  \begin{subfigure}[t]{0.49\textwidth}
    \centering
    \caption{Exchange insured}
    \includegraphics[width=\linewidth]{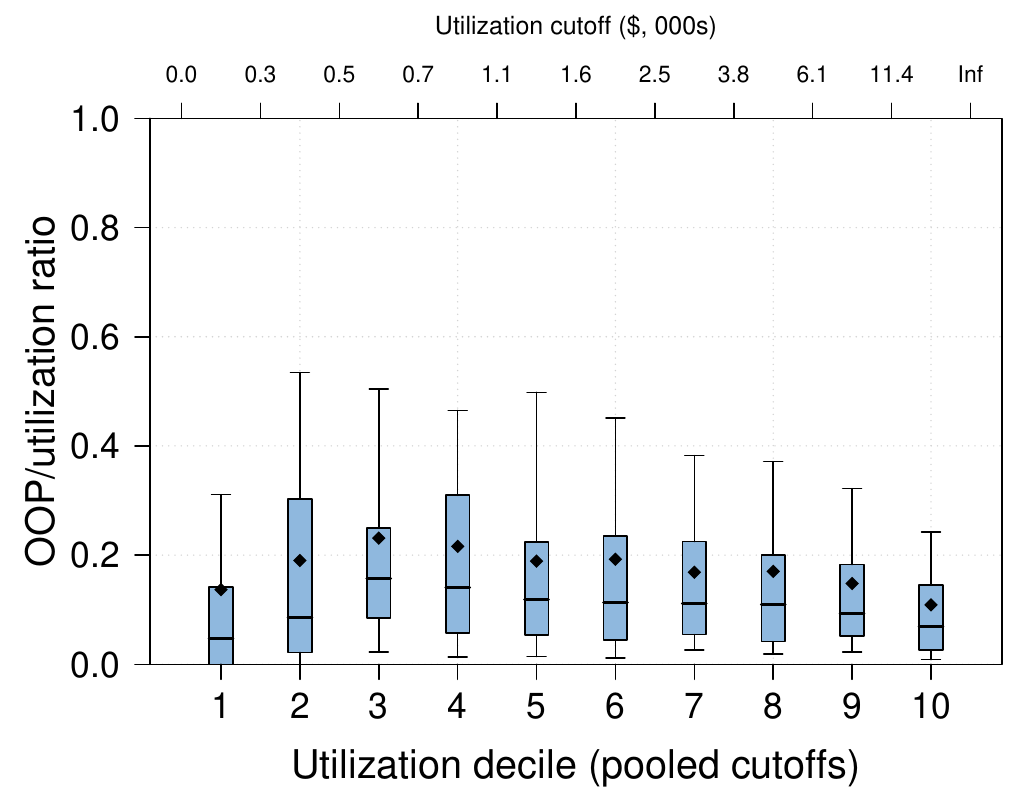}
  \end{subfigure}\hfill
  \begin{subfigure}[t]{0.49\textwidth}
    \centering
    \caption{Uninsured}
    \includegraphics[width=\linewidth]{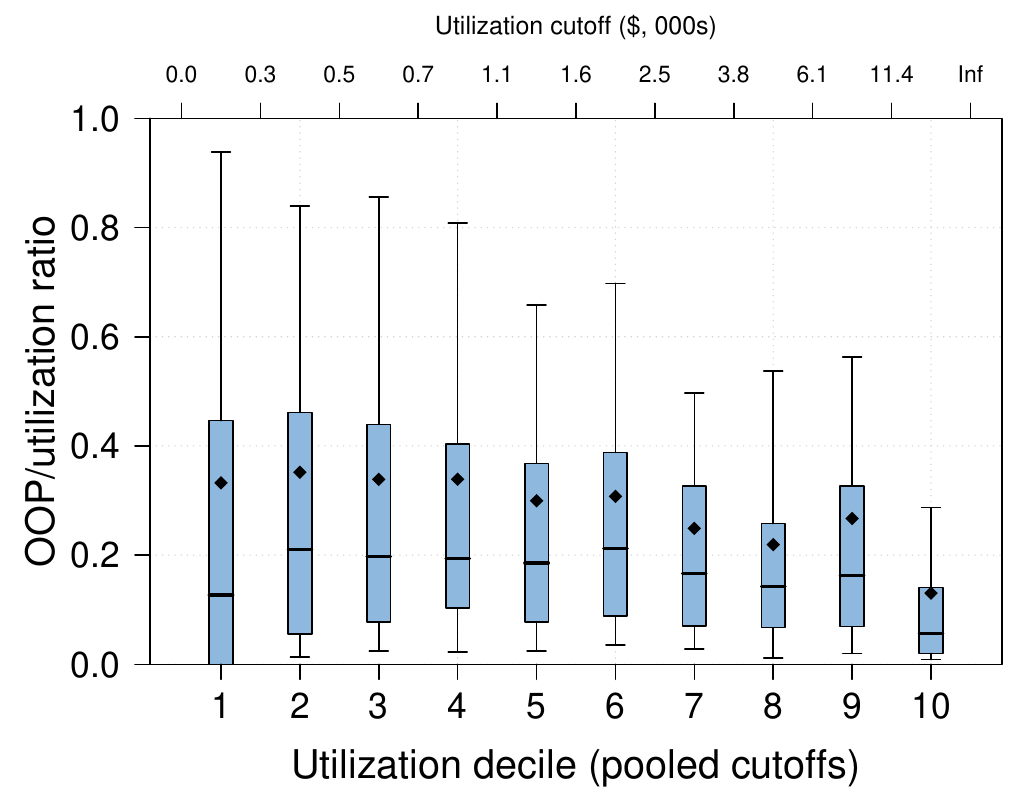}
  \end{subfigure}

    \medskip
  \footnotesize

  Notes: Each panel summarizes, within each decile of total utilization, the distribution across panelist-year observations of OOPs as a share of utilization. The boxes indicate interquartile ranges, the horizontal lines indicate medians, the whiskers indicate 10/90 ranges, and the diamonds indicate means. Deciles are defined over the pooled sample of uninsured and insured panelists. The cutoffs are displayed across the top of each panel. The sample includes exchange-eligible panelists pooled across 2014--2019; the insured panel covers panelists with at least six months of exchange coverage and no months of uninsurance, and the uninsured panel covers those uninsured for all twelve months. The ratio is winsorized at its weighted 98th percentile within each panel.
  \end{figure}

Figure \ref{fig:oop_util_ratios} shows the distribution of OOPs as a share of utilization that the exchange insured (panel (a)) and the uninsured (panel (b)) face within each utilization decile, displaying the mean, median, interquartile range, and 10/90 range. In the bottom decile, the uninsured pay an average of \OOPRatioMeanUninsDecOne\% of utilization out of pocket, with a standard deviation of \OOPRatioSDUninsDecOne\%, compared with \OOPRatioMeanInsDecOne\% and \OOPRatioSDInsDecOne\% for the exchange insured. In the top decile, the average shares are similar (\OOPRatioUninsDecTen\% and \OOPRatioMeanInsDecTen\%), but the standard deviation for the uninsured remains about twice that for the insured (\OOPRatioSDUninsDecTen\% against \OOPRatioSDInsDecTen\%).\footnote{Our estimation allows OOPs to depend on a consumer's income; the uninsured face greater OOP uncertainty at any given level of utilization even conditional on income.}
Averaging across panelist-years, the uninsured pay \OOPRatioMeanUnins\% of their utilization out of pocket against \OOPRatioMeanIns\% for the exchange insured. In summary, uninsurance looks like a catastrophic insurance plan, but with a highly uncertain level of coverage conditional on  utilization.\footnote{\citet{Mahoney2015} also notes how uninsurance resembles catastrophic insurance based on the average share of charges paid out of pocket by the uninsured (see his Figure~1, Panel~A). Our Figure \ref{fig:utilization shares for uninsured}, which focuses on the share of utilization rather than charges, adds to this observation the fact that this coverage is highly uncertain.}

\section{Features of the ACA exchanges}\label{sec:ACA features}

We now describe institutional features of the exchanges that are relevant for our analysis.

\subsection{Eligibility} \label{sec:eligibility}
The ACA exchanges serve those ineligible for Medicaid, a public program providing insurance to low-income individuals. Medicaid covers those with household incomes below 138\% of the Federal Poverty Level (FPL) in states that expanded the program under the ACA (\textit{expansion states}) and below 100\% of the FPL in non-expansion states.  In 2019, the FPL for a single-member household was \$12,490 and increased by \$4,420 for each additional household member; these amounts are adjusted for inflation each year.\footnote{Online Appendix \ref{appendix:FPL} provides these amounts for each year in the sample period.} Eligibility for premium subsidies on the ACA exchanges also depends on household income relative to the FPL (Section \ref{subsec:premsub}).

We model insurance take-up as an individual choice, and we use an individualized version of household income that accurately describes a consumer's eligibility for the ACA exchanges and for premium subsidies. Specifically, for a panelist $j$ whose household has $n$ members and income $Y_{jt}$, we define $y_{jt} = Y_{jt} \times FPL_t(1)/FPL_t(n)$, where $FPL_t(n)$ is the FPL for a household of size $n$ in year $t$. Both exchange eligibility and subsidy eligibility depend on household income relative to the household's FPL, and by construction this equals the panelist's individualized income $y_{jt}$ relative to the single-person FPL.

    We restrict the sample of exchange-eligible panelists based on age and income. Specifically, we exclude individuals younger than 25 or older than 64 (including those who turn 65 during their time in the MEPS panel), as well as those with incomes below 138\% of the FPL. Individuals under 25 are generally covered by parental plans, whereas those 65 and older are eligible for Medicare. As noted above, individuals with incomes below 138\% of the FPL were eligible for Medicaid in expansion states whereas those with incomes under 100\% of the FPL were eligible in non-expansion states. We use the 138\% threshold to ensure that  Medicaid-eligible consumers are consistently excluded from the sample. In estimating our choice model, we additionally restrict the sample to consumers whom we classify as having chosen either exchange insurance or uninsurance for the year, as described in Section \ref{subsec:turnover}. This restriction drops individuals who held non-exchange insurance in the first three months of the year.
    Online Appendix Table \ref{tab:summary_stats} reports summary statistics for the resulting sample.
    
\subsection{Age-adjusted community rating}\label{sec:commrating}

\begin{figure}[h!]
          \begin{minipage}[t]{0.49\textwidth}
              \centering
              \caption{Schedule of relative premiums by age}
              \label{fig:ageschedule}
              \includegraphics[width=0.8\textwidth]{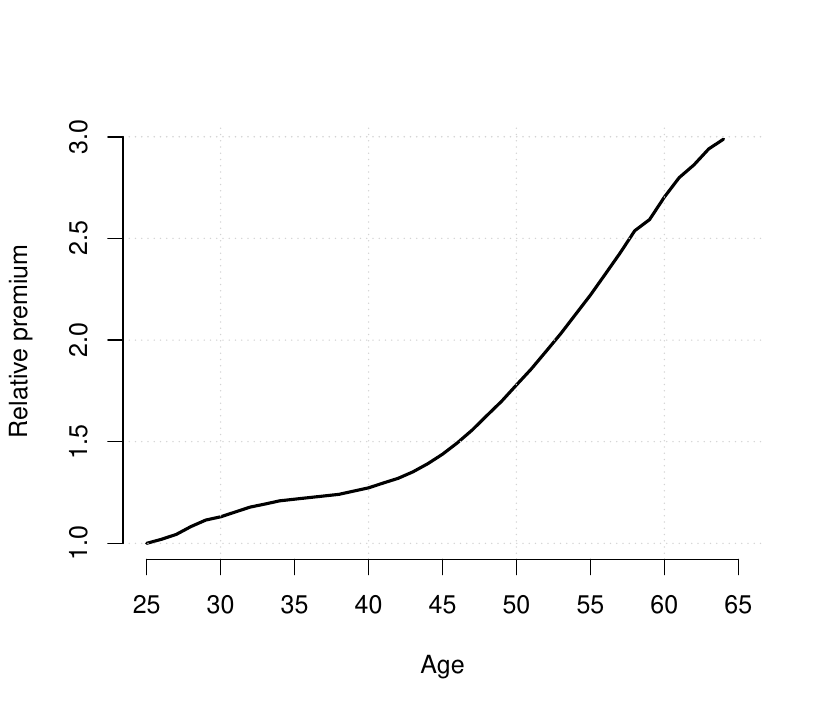}
          \end{minipage}\hfill
          \begin{minipage}[t]{0.49\textwidth}
              \centering
              \caption{Applicable-percentage schedule for premium subsidies}
              \label{fig:subsidies}
              \includegraphics[width=0.8\textwidth]{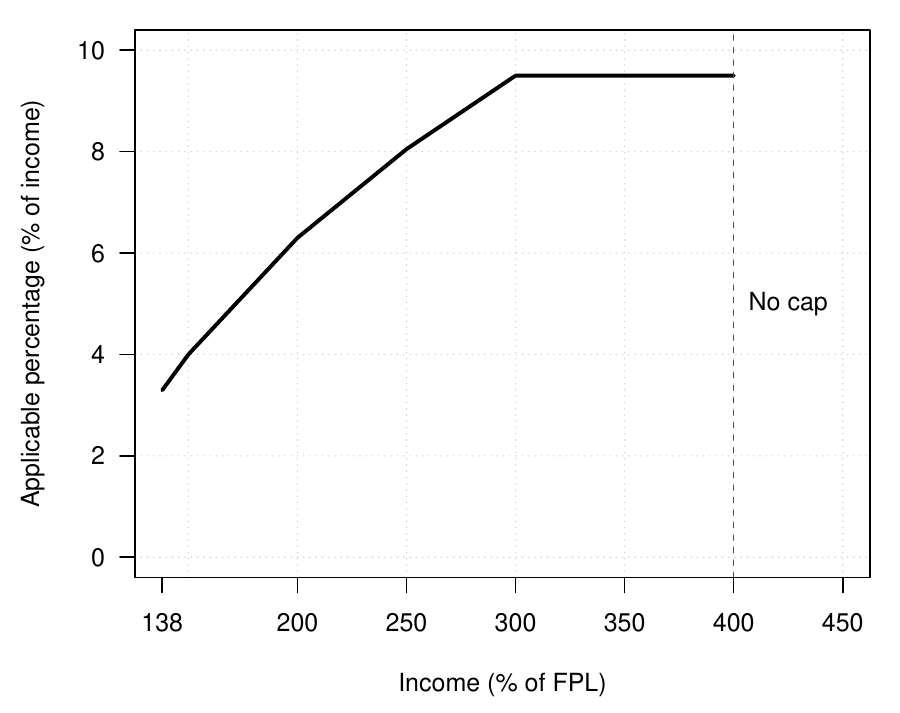}
          \end{minipage}
      \end{figure}

    The ACA enacted a modified version of 
    community rating that prevents insurers from pricing based on a consumer's observable pre-existing health conditions but in which premiums vary with a consumer's age $a_{jt}$ according to a regulated schedule that we denote by $\bar{p}(p_{25},a_{jt})$. Figure \ref{fig:ageschedule} 
    displays the ratio of the premiums charged to consumers of various ages relative to those charged to a 25-year-old. Premiums increase by about a factor of three from age 25 to age 64. 
     As noted in \citet{handel2015equilibria}, community rating exacerbates adverse selection because insurers are not allowed to price based on medical conditions.

\subsection{Premium subsidies}\label{subsec:premsub}

Under the ACA, consumers with household incomes below 400\% of the FPL are eligible for premium subsidies that cap their exchange insurance premiums at a fraction of household income. This fraction is set by a statutory schedule of applicable percentages that increases in income relative to the FPL, as shown by Figure \ref{fig:subsidies}. Premium subsidies are determined at the level of a tax family, which includes an individual, their spouse (if married filing jointly), and any dependents claimed on their tax return. The family's pre-subsidy premium is the sum of the premiums of the members who enroll. The combined post-subsidy premium that the family owes is then the minimum of the pre-subsidy amount and the family's applicable percentage multiplied by its income.

Although exchange participation is an individual decision in that family members can make different decisions, the family-level determination of premium subsidies makes their choices interdependent. We abstract from this interdependence in measuring post-subsidy premiums for individuals whose tax families have multiple exchange-eligible members (i.e., those aged 25--64 without non-exchange insurance); such individuals account for  \ShareMultiEligible\% of our sample. For such individuals, we compute the family's total post-subsidy premium when all eligible members participate and divide this amount equally among them to obtain the premium facing each.

\subsection{Cost-sharing reductions}\label{sec:CSRs}

Plans marketed under the ACA Silver tier also feature cost-sharing reductions (CSRs) for consumers with incomes below 250\% of the FPL, which raise the plan's actuarial value in steps from the standard Silver level of 70\% to as much as 94\% for the lowest-income enrollees (see Online Appendix Table \ref{tab:silver}). As we explain in Section \ref{sec:est-step3}, our model captures how OOPs for insured consumers vary with income without imposing the specific form of this schedule.
  
\subsection{Individual mandate}\label{sec:IM}

The ACA introduced a penalty for remaining uninsured known as the individual mandate. The penalty was assessed at the household level  and, between 2016 and 2018, equaled 2.5\% of household income above the tax-filing threshold (\$12,000 for a single filer in 2018), subject to a minimum determined by the number of uninsured household members (\$695 per uninsured adult) and a maximum based on national average exchange premiums (\$3,816 per uninsured person in 2018). The penalty phased in over the ACA's first years, rising from 1\% of income above the tax-filing threshold (with a \$95 minimum per uninsured adult) in 2014 to 2\% (\$325) in 2015, before reaching its permanent level in 2016 and being eliminated in 2019.\footnote{Massachusetts, New Jersey, and the District of Columbia had their own penalties in force in 2019, after the federal penalty was eliminated. Given that we lack state identifiers in the public MEPS data, we do not account for these penalties. Note that state-level mandates in California, Rhode Island, and Vermont took effect only in 2020, after our sample period.} At the median household income of \$\MandateMedianIncome{} in our exchange-eligible population in 2018, the mandate penalty for a single-member household would be \$\MandatePenaltyAtMedian{}. In our consumer-level analysis, we compute an individualized mandate penalty for each consumer as the difference between that consumer's household-level mandate penalty when the consumer is uninsured and when the consumer is insured, holding fixed the coverage of other household members.\footnote{A household here is a tax family, as defined in Section \ref{subsec:premsub}.}

The mandate involved numerous exemptions. We adjust the mandate penalty that a consumer faces to account for the three that we can measure in MEPS. First, the penalty was waived if the cheapest post-subsidy Bronze exchange premium exceeded 8\% of household income, in which case coverage was considered unaffordable. Second, individuals with income below the tax-filing threshold were exempt. Third, a consumer's first uninsured spell was exempt if it was shorter than three months. Other exemptions cannot be measured in MEPS, including those for hardship (which covered circumstances such as homelessness, domestic violence, and the death of a close family member), religious objection, membership in a health care sharing ministry or an Indian tribe, and incarceration.

In addition, collection was incomplete even after accounting for exemptions.
This in part reflects the IRS's limited wherewithal to 
collect penalties: by statute, it could not use liens, levies, or criminal prosecution to collect penalty amounts and could recover them only by offsetting tax refunds.\footnote{See I.R.C.\ \S5000A(g)(2).}  Consistent with incomplete collection, \citet{tigta2017} finds that the IRS did  not pursue roughly 3.3~million ``silent'' returns reporting neither coverage, an exemption, nor a payment. 

When we compute from MEPS the implied penalties owed in 2015 by uninsured individuals after taking account of the affordability, tax-filing threshold, and short-gap exemptions, we project that of the \MandateReturnsUnins{} million returns with an uninsured individual, \MandateReturnsNoExempt{} million had no exemption and owed \$\MandateOwedBn{} billion. Instead, the IRS collected \$\MandateCollectedBn{} billion in 2015,\footnote{See \citet{crs2018mandate}.} only \MandateCollectedPct\% of the amount owed according to our calculations.\footnote{These figures are consistent with the literature. \citet{shantz2018srp} analyze the mandate using the Current Population Survey (CPS), which identifies only full-year uninsurance, and find 11.2 million returns owing \$9.2 billion in 2015, of which the IRS collected 33\%. Restricting our calculation to families with a full-year-uninsured member, we find 11.3 million returns owing \$11.9 billion, implying a collection rate of 26\%. Using tax return data, \citet{lurie2021mandate} find that those subject to the penalty paid about \$20 per uninsured month in 2016 against a statutory \$45.} We therefore account for non-compliance in our model. 

\subsection{Exchange participation and turnover}\label{subsec:turnover}

 MEPS records coverage by month, not enrollment decisions, so we infer each consumer's decision for a calendar year from their coverage in its first three months. Coverage chosen during open enrollment, which begins in the preceding November, takes effect as early as January 1 and, in the first years of our sample, as late as March 1. We therefore classify consumers who held exchange coverage in March, having begun it in January, February, or March, as having chosen insurance, and those who were uninsured in all three months as having chosen uninsurance.
 
We treat each consumer's open-enrollment decision as a decision for the full calendar year, and we match the model's predictions of these full-year decisions to the open-enrollment participation rates observed in MEPS. Consumers can in fact join an exchange later in the year after a ``qualifying life event,'' and they can drop coverage. Turnover is modest enough, however, to make this approach reasonable.

Two pieces of evidence in the Online Appendix support this. First, Figure \ref{fig:Part} shows that the open-enrollment participation rate for 2015--2019 is close in every year to three alternative measures that mid-year entry and exit would make diverge: the shares of consumers insured in all twelve months and in at least one month, and the average monthly share insured. Second, Figure \ref{fig:attrition_decomp} follows consumers from April to December. Of those who enrolled during open enrollment, \ChurnExchExitDec\% leave exchange coverage by December (\ChurnExchToUninsDec\% for uninsurance and \ChurnExchToEmployerDec\% for employer coverage); of those who were uninsured in January--March, only \ChurnUninsToExchDec\% later enroll in an exchange plan. We regard these levels as low enough to justify our assumption that consumers make their open-enrollment decisions expecting to hold to them for the full year.

\section{Model}\label{sec: model}

We develop a model that captures key factors that the academic and non-academic literatures hypothesize as shaping participation and welfare in  the ACA exchanges. In addition to adverse selection (due to community rating and private information), the model features (i) public premium subsidies, (ii) mandate penalties, (iii) uncompensated care, (iv) preference or distaste for insurance, and (v) the possibility that consumers underweight out-of-pocket expenses relative to premiums (``myopia''). We embed these forces in an equilibrium model of interactions among consumers and insurers regulated by the government.

\subsection{Consumers}\label{subsec: consumers}

There is a population of consumers who may purchase health insurance in the individual market. Each consumer $j$ is between 25 and 64 years old. In each year $t$, consumer $j$ has a concave utility index $U_{jt}(\cdot)$ over total consumption. We specify $U_{jt}(\cdot)$ as a constant absolute risk aversion (CARA) utility function
\begin{equation}\label{eq: utility}
    U_{jt}(c_{jt})= -e^{-\gamma_{jt}\times c_{jt}},
\end{equation}
where $\gamma_{jt}$ is the consumer's risk aversion coefficient and $c_{jt}$ is $j$'s consumption level in year $t$. 

Consumption is a function of the consumer's insurance choice $I_{jt}\in\{0,1\}$ at the beginning of the year, where $I_{jt}=1$ and $I_{jt}=0$ respectively represent being insured and uninsured during year $t$:\footnote{Medical utilization $m_{jt}$ in the model perfectly treats an individual's medical needs, so utility is only impacted by the share of $m_{jt}$ an individual must pay out of pocket. When we consider moral hazard in Online Appendix \ref{appendix: moral hazard }, an individual's choice of medical utilization will directly enter utility.}
\begin{equation}\label{eq: consumption}
    c_{jt} = 
    \begin{cases}
        y_{jt} - p^c_{jt}- OOP^c_{jt}(I_{jt}=1) + 
            z_{jt}, & I_{jt} = 1 \;\;
            \text{ (Insured)} \\
        y_{jt} - OOP^c_{jt}(I_{jt}=0) - \phi\ell_{jt}, 
            & I_{jt} = 0 \;\;
             \text{ (Uninsured)}
    \end{cases} 
\end{equation}
 In equation (\ref{eq: consumption}), $y_{jt}$ is consumer $j$'s income during year $t$ and $p^c_{jt}$ is the premium net of government subsidies 
that is paid by consumer $j$ if insured in year $t$. When the gross premium charged by insurers for consumer $j$ is $p_{jt}$, the government covers the gap between $p_{jt}$ and $p^c_{jt}$ as a subsidy. $OOP^c_{jt}(\cdot)$ captures the 
individual's \textit{perceived} out-of-pocket medical expenses, which depend on insurance status. As in \citet{abaluck2011choice}, we allow for the possibility that consumers may discount out-of-pocket expenses (relative to premiums), generating a gap between expenses as perceived by the consumer $OOP^c_{jt}$ and \textit{actual} out-of-pocket expenses $OOP_{jt}$. We formulate this difference by letting
\begin{equation}\label{eq: OOP myopia/uncompesated care}
    OOP^c_{jt}=\mu_{jt}\times OOP_{jt},
\end{equation}
where $\mu_{jt}\in[0,1]$ captures the fraction of $OOP_{jt}$ that consumer $j$ takes into account when making insurance choices. There are several ways to interpret a value of $\mu_{jt}$ below one, among which we do not distinguish: consumers may be optimistic about their health; they may downweight cost-sharing provisions because these are costly to understand, as in \citet{brown2024endogenous}; or they may face financial constraints that make them more concerned about immediate premium payments than about later OOPs. We allow $\mu_{jt}$ to depend on income $y_{jt}$ and age $a_{jt}$.

A consumer's actual OOPs are random, which is the reason why insurance may be socially valuable. They depend on utilization of medical services $m_{jt}$,  a random element $\xi_{jt}$, insurance status $I_{jt}$, and income $y_{jt}$: $OOP(m_{jt}, \xi_{jt} |I_{jt},y_{jt})$. When insured, the consumer's OOPs can depend on income because of the cost-sharing reductions we described in Section \ref{sec:CSRs}. When uninsured, a consumer's income may affect their ability to access uncompensated care. Section \ref{sec:est-step3} gives the functional form for $OOP_{jt}(\cdot)$ that we estimate.

The term $z_{jt}$ governs consumer tastes for insurance that are unrelated to the pecuniary elements of premiums and coverage of medical expenses.  We model this taste as a function of the consumer's income, census region, and year (Section \ref{sec:est-step4}).  Non-pecuniary costs may include any hassle costs in signing up for exchange insurance \citep{ShepardWagner2022,McIntyre2021} as well as any politically motivated distaste for the ACA exchanges. On the other hand, consumers may value insurance over and above its financial benefits.  For example, gaining access to uncompensated care may require costly effort. Failing to pay medical bills may also prompt collection efforts and damage consumers' credit records \citep{brevoort2020credit}. Another possibility is that the insured receive higher-quality medical care than the uninsured.\footnote{Our approach does not require that the insured and the uninsured receive the same quality of care. We construct our utilization measure $m_{jt}$ from the treatments that MEPS panelists receive, and these measures may miss differences in quality, or the composition of treatments at a given level of $m_{jt}$ may differ by insurance status. Our estimates of the OOP distributions conditional on a consumer's health state and insurance status, which are what matter for the financial side of the insurance choice, remain valid as long as our utilization measure is a good proxy for the care on which an uninsured consumer's OOPs depend. An uninsured consumer would then derive lower utility from medical care than an insured one, which our estimates of $z_{jt}$ would pick up.}

Finally, $\ell_{jt}$ denotes any mandate penalty that consumer $j$ is supposed to pay in year $t$ if uninsured. We introduce the coefficient $\phi$ to capture non-compliance and unobserved exemptions, as we discussed in Section \ref{sec:IM}.

 As we will describe in more detail in Section \ref{sec:estimation}, we allow for the possibility that at the time of purchasing insurance the consumer may have more information than do insurers about their likely medical needs, and hence OOPs.  Specifically, while both insurers and consumers know the health risks implied by the consumer's past diagnoses and demographics, captured in a \textit{risk score} $\lambda_{jt} $ that we estimate in Section \ref{sec:est-step2}, consumers may observe an additional signal $\varepsilon^0_{jt}$ about their health status.\footnote{We allow for private information but not moral hazard (i.e., a consumer's utilization $m_{jt}$ depending directly on whether they are insured) in our main analysis. 
 In Online Appendix \ref{appendix: moral hazard }, we estimate an extension of our model that includes a calibrated moral hazard effect. The results are similar to those in the main text.}

Consumer $j$'s optimal insurance decision $I^*_{jt}$ at time $t$ is the choice that maximizes expected utility:
\begin{equation}\label{eq: optimal insurance decision static}
    I^*_{jt}(p^c_{jt},\ell_{jt},\mu_{jt},z_{jt},\gamma_{jt},\lambda_{jt}, \varepsilon_{jt}^0)=\arg\max_{I\in\{0,1\}}\mathbb{E} \left[ U_{jt}( c_{jt}) |I, p^c_{jt},\ell_{jt},\mu_{jt},z_{jt},\gamma_{jt},\lambda_{jt}, \varepsilon_{jt}^0\right],
\end{equation}
where the expectation is over the random realizations of consumption generated by the consumer's \textit{ex ante} uncertain medical needs.

\subsection{Equilibrium among insurers}\label{subsec: insurer equilibrium}

Insurers partially protect their enrollees against uncertainty in realized medical utilization $m_{jt}$. 
We assume that (i) insurers are homogeneous in all aspects of their services, (ii) they comply with the regulations set in place by the government, and (iii) the premiums $\textbf{p}^*=\{p^*_{jt}\}_{jt}$  they charge yield a common and fixed proportional markup over expected costs. 
We set the markup factor $\tau \geq 1$ based on the
ACA's Medical Loss Ratio (MLR) regulation that stipulates that insurers pay out at least 80\% of premium revenue to consumers as claims or other benefits (so $\tau = (1/0.8)=1.25$). This markup over expected insurance costs captures a combination of administrative costs and profit
  margins.\footnote{Loss ratios were generally near the
  80\% floor after the market stabilized following the ACA's early
  years. \citet{fehrkff2020} report average individual market medical
  loss ratios of 82\% in 2017, 70\% in 2018, and 79\% in 2019. The ACA's MLR regulation requires insurers to issue rebates to enrollees that offset shortfalls relative to the 80\% threshold.} 

When we consider pricing under the ACA community-rating rules, equilibrium determines the premium $p_{25}$ for an age-25 consumer, with premiums $p_{jt}$ for all older consumers determined  by the regulated age schedule that we discussed in Section \ref{sec:commrating}: $p_{jt}(p_{25})=\bar{p}(p_{25},a_{jt})$. The equilibrium premium $p_{25}^*$ then satisfies:
\begin{equation}\label{eq: equi cdn}
        \int 
          \mathbb{E}\left[
    (p_{jt}(p_{25}^*)-\tau(m_{jt}-
    OOP_{jt}))
   \cdot I^*_{jt}(p^c_{jt},\ell_{jt},\mu_{jt},z_{jt},\gamma_{jt},\lambda_{jt}, \varepsilon_{jt}^0) | p_{25}^*, \ell_{jt},\mu_{jt},z_{jt},\lambda_{jt}
    \right] dj =0,
\end{equation}
where the expectation is over realizations of each consumer $j$'s private information $\varepsilon^0_{jt}$, risk aversion $\gamma_{jt}$, medical utilization $m_{jt}$, and OOP shock $\xi_{jt}$.
In (\ref{eq: equi cdn}), we integrate over consumers who have different risk scores $\lambda_{jt}$ and who condition their insurance decisions on this information. Because under community rating insurers cannot condition premiums on a consumer's risk score, consumer decisions based on their knowledge of $\lambda_{jt}$ effectively add to the adverse selection present due to $\varepsilon_{jt}^0$ \citep{handel2015equilibria}.\footnote{When we later consider risk-based pricing, a version of condition (\ref{eq: equi cdn}) must hold for each value of $\lambda_{jt}$. There is still adverse selection then, but only due to $\varepsilon_{jt}^0$.}
There may be no value of $p^*_{25}$ leading to purchases of insurance such that (\ref{eq: equi cdn}) holds, in which
 case the market unravels.\footnote{In principle, there may also be multiple values of $p_{25}^*$ satisfying condition (\ref{eq: equi cdn}). Our algorithm for computing equilibria, which we describe in Online Appendix \ref{appendix:eqm-algorithm}, selects the lowest premium and highest participation equilibrium, although we do not find multiple equilibria in practice.} 
Our notion of equilibrium captures adverse selection: high premiums discourage healthy individuals from purchasing insurance, which raises premiums further and drives more healthy individuals from the market.

\section{Estimation} \label{sec:estimation}

\subsection{Overview} \label{sec:est-overview}

We estimate the model in four steps. In Step 1, already described in Section \ref{sec:true uncompensated care}, we construct a utilization measure $m_{jt}$ that is comparable across insured and uninsured consumers. In Step 2, we estimate a model of health risk, which comprises a \textit{risk score} $\lambda_{jt}$ based on prior-year diagnostics and demographics as well as uncertainty around this risk score. In Step 3, we estimate the conditional distribution of OOPs given utilization and income, separately for insured and uninsured consumers, which translates health risk into the financial risk a consumer would face under each insurance status. In Step 4, we estimate the parameters of the choice model (\ref{eq: optimal insurance decision static}), including consumer myopia and non-pecuniary tastes for insurance, using the results of the prior steps as inputs. We describe these steps in turn.

\subsection{Step~2: Health-risk model}
\label{sec:est-step2}

We summarize consumer $j$'s health status in a year by an index $h_{jt}=\lambda_{jt}(d_{j,t-1})+\varepsilon_{jt}$, where $d_{j,t-1}$ is
the consumer's vector of pre-period diagnostic indicators (including demographics) and $\varepsilon_{jt}$ is an idiosyncratic residual. The risk score 
\begin{equation} \label{eq: risk score}
    \lambda_{jt}(d_{j, t - 1}) = e^{\theta^\lambda_{t} + \eta^\lambda_{\text{region}(j)}}d_{j, t - 1}'\beta^\lambda
\end{equation}
is a function of $d_{j, t - 1}$, as well as year and region fixed effects.\footnote{The region fixed effects capture geographic variation in medical intensity \citep{finkelstein2016sources}. The risk score $\lambda$ is similar to the Adjusted Clinical Groups (ACG) measure used in \citet{handel2013adverse} and \citet{handel2015equilibria}.} The residual is assumed to be normally distributed and heteroskedastic: $\varepsilon_{jt} \sim N(0, \sigma_{jt}^2)$, with 
\begin{equation}
\log(\sigma_{jt})=\sigma_{\text{cons}}+\sigma_{\lambda}\,\lambda_{jt}.
\label{eq:sigma_lambda}
\end{equation}
Here, as throughout the text, we abbreviate $\lambda_{jt}(d_{j, t - 1})$ by $\lambda_{jt}$.
We model utilization with a two-part structure that captures both the extensive and intensive margins:
\begin{equation}
m_{jt}=
\begin{cases}
0, & \text{with probability } 1-\rho_{jt},\\
g(h_{jt}), & \text{with probability } \rho_{jt},
\end{cases}
\label{eq:m_twopart}
\end{equation}
with intensive margin
\begin{equation}
g(h_{jt})=\log(1+e^{h_{jt}})+\nu\,\big[\log(1+e^{h_{jt}})\big]^{q},
\label{eq:g_function}
\end{equation}
and logit extensive margin
\begin{equation}
\rho_{jt}=\frac{e^{(\alpha+h_{jt})/\chi}}{1+e^{(\alpha+h_{jt})/\chi}}.
\label{eq:rho_extensive}
\end{equation}
 The first term in $g(\cdot)$ is a smooth approximation of $\max(0, h_{jt})$, which is close to linear for positive $h_{jt}$ and close to zero otherwise. The second term, with weight $\nu$, permits a flexible degree of convexity (governed by the parameter $q$) of utilization in the health index $h_{jt}$. This allows us to fit the heavy right tail of utilization. The logit form of $\rho_{jt}$ relates the probability of any utilization to the same health index $h_{jt}$, scaled by a factor $\chi$ governing the sensitivity of this probability to $h_{jt}$.

We allow consumers to have private information about their health. As we describe in Section \ref{sec:est-step4}, we decompose $\varepsilon_{jt}$ into a component $\varepsilon^0_{jt}$ that the consumer observes before choosing insurance and a component $\varepsilon^1_{jt}$ that is realized afterward. Note that whether the consumer requires any medical utilization is additionally uncertain at the time of choice.

The vector of pre-period diagnostics $d_{j,t-1}$ that we consider includes 750 variables: 687 indicators for fine ICD categories (e.g., asthma or diabetes mellitus), 31 indicators for coarse ICD disease categories (e.g., respiratory system diseases or endocrine and metabolic diseases), counts of distinct diagnoses and their powers, and 26 indicators for priority conditions.\footnote{MEPS designates ``priority conditions'' and asks each panelist whether a medical professional has ever diagnosed them with any of them. The conditions are high blood pressure, coronary heart disease, angina, heart attack, other heart disease, stroke, emphysema, chronic bronchitis, high cholesterol, diabetes, joint pain, arthritis, asthma, and cancer by site (bladder, breast, cervix, colon, lymphoma, melanoma, prostate, non-melanoma skin, skin of unknown type, and other). We also include indicators for whether the panelist still has asthma, has had an asthma attack in the past 12 months, and has ever been diagnosed with any cancer. These indicators characterize medical history, whereas the ICD codes describe active conditions.} It also includes a cubic in age, an indicator for female gender, and interactions of the age cubic terms and gender. To avoid overfitting, we select among them using $10$-fold cross-validated Lasso at the penalty minimizing cross-validated error, leaving year, region and the cubic age-by-sex terms unpenalized. The selection procedure retains 63 of the 750 diagnostic variables.

 With the selected diagnostics in hand, we estimate the parameters of \eqref{eq: risk score}--\eqref{eq:rho_extensive} jointly by GMM. The moment conditions are: (i)~the covariances with utilization $m_{jt}$ of each selected regressor, comprising the retained diagnostics and the demographic terms; (ii)~mean utilization by year and region; (iii)~mean utilization by decile of the risk score $\lambda_{jt}$; (iv)~the variance of utilization by decile of $\lambda_{jt}$; and (v)~the share of consumers with strictly positive utilization within each decile of $\lambda_{jt}$. We weight each moment by the inverse of its estimated sampling variance, which we evaluate at preliminary estimates of the parameters obtained by maximum likelihood.

\begin{figure}[t]
\begin{center}
    \caption{Fit of health-risk model}
    \label{fig:lambda_fit}

    \begin{subfigure}{0.33\textwidth}
        \caption{Mean}
        \includegraphics[width=\textwidth]{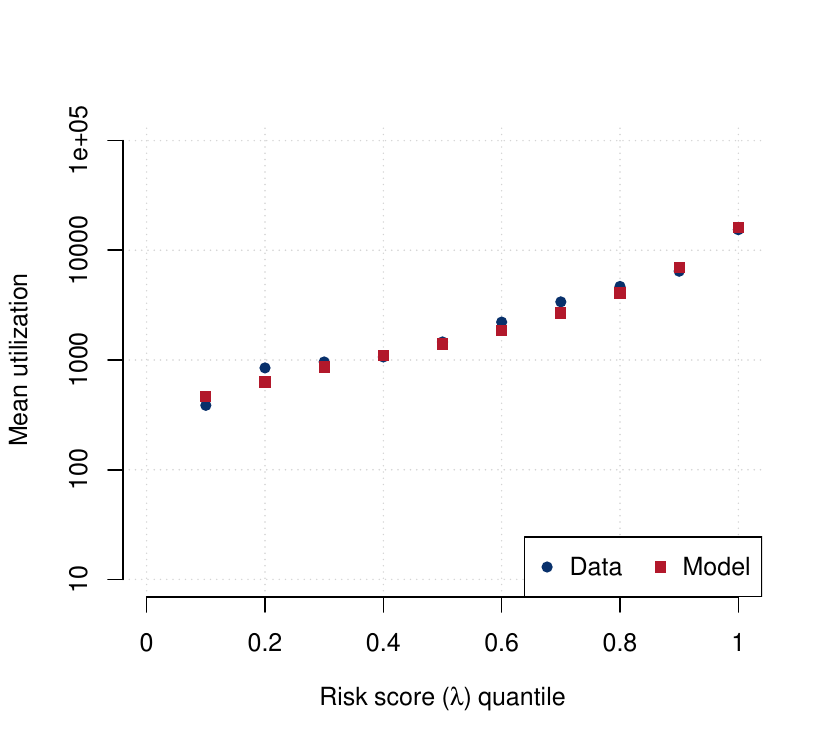}
    \end{subfigure}%
    \begin{subfigure}{0.33\textwidth}
        \caption{Standard deviation}
         \includegraphics[width=\textwidth]{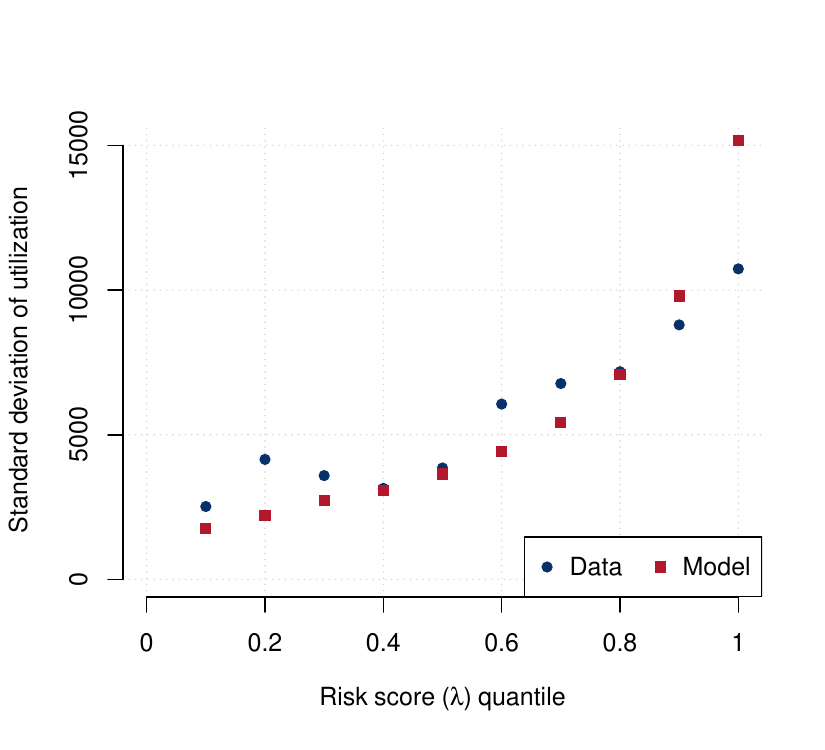}
    \end{subfigure}%
    \begin{subfigure}{0.33\textwidth}
        \caption{Skewness}
        \includegraphics[width=\textwidth]{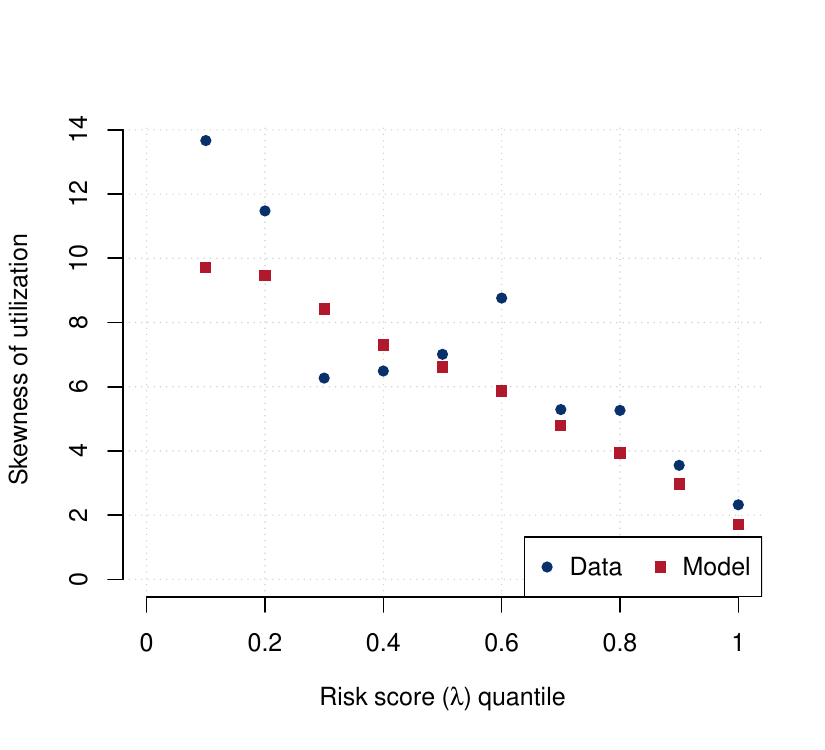}
    \end{subfigure}

\end{center}

      \medskip
      \footnotesize

Notes: Each panel compares a moment of annual medical utilization in the data with the same moment simulated from the estimated risk model, within deciles of the estimated health-risk score. The standard deviation and skewness are computed after trimming utilization above the 99.5th percentile of the observed distribution.
\end{figure}

\paragraph{Estimates and fit.}
Selected parameter estimates and their standard errors are
reported in Table~\ref{tab:lambda_estimates}.  The estimates of $\nu$ and $q$ imply that utilization is strongly convex in the health index $h_{jt}$, which allows the model to reproduce the heavy right tail of utilization. The negative estimate of $\sigma_{\lambda}$ indicates that the dispersion of the residual $\varepsilon_{jt}$ declines with the risk score.
Figure~\ref{fig:lambda_fit} displays the in-sample fit of the model along three moments of the
conditional distribution of utilization within deciles of the risk
score: mean, standard deviation, and skewness. The model captures the
level and dispersion of utilization across the distribution of health
risk well, and additionally fits well the right tail of utilization
 as captured by skewness.

  \begin{table}
      \begin{center}
          \caption{Health-risk model estimates}
          \label{tab:lambda_estimates}
    
          \begin{filecontents*}{presentation_exhibits_postVA3/lambda_estimates_table_SE.csv}
var,val,se
$\alpha$,-2.912,(0.077)
$\chi$,0.078,(0.312)
$\sigma_{\text{cons}}$,0.728,(0.058)
$\sigma_{\lambda}$,-0.047,(0.010)
$\nu$,0.571,(0.090)
$q$,5.212,(0.152)
\end{filecontents*}
\csvreader[tabular = c | c c,
              table head      = \hline\hline
                  Coef. & Estimate & SE \\ \hline\hline,
              late after last line = \\\hline\hline]
          {presentation_exhibits_postVA3/lambda_estimates_table_SE.csv}
          {var = \rowvar, val = \rowest, se = \rowse}
          {\rowvar & \rowest & \rowse}
      \end{center}

      \medskip
      \footnotesize
      
          Notes: The ``SE'' column reports analytical GMM standard errors.
  \end{table}

\subsection{Step~3: Conditional out-of-pocket expense distributions}
\label{sec:est-step3}

We estimate the conditional distribution of out-of-pocket expenses given utilization, separately for exchange-insured and uninsured
consumers. We model OOPs under a given insurance status $I_{jt}$ (which we suppress in the notation for simplicity) as follows:
$OOP_{jt}(m_{jt}, \xi_{jt} | y_{jt}) = 0$ when $m_{jt} = 0$ (where $y_{jt}$ is again the individual's income), and otherwise
    \begin{equation}\label{eq:OOPspec}
       \frac{OOP_{jt}(m_{jt}, \xi_{jt} |y_{jt})}{m_{jt}} =
           \Lambda\big(\kappa_0(m_{jt}) + \kappa_y(m_{jt})\log(\tilde y_{jt}) + \xi_{jt}\big),
  \end{equation}
  where $\Lambda(x)=e^x/(1 + e^x)$ is the logistic transformation, $\tilde y_{jt}=y_{jt}/FPL_t(1)$ is income
  relative to the FPL, $\xi_{jt}$ is a disturbance that is iid conditional on observables (explained
  below), and the intercept $\kappa_0(\cdot)$ and income slope $\kappa_y(\cdot)$ are each natural cubic
  splines in $\log(m_{jt})$. The spline $\kappa_0(\cdot)$ flexibly captures how the share of utilization paid out of pocket varies
  with the level of utilization, and $\kappa_y(\cdot)$ allows the relationship between this share and
  income to differ across utilization levels.\footnote{In general, a natural cubic spline is a piecewise-cubic function whose pieces join smoothly at points called \textit{knots} and that is linear beyond  boundary knots, points chosen at extreme values of the function's domain.  We specify one interior knot, at the median value of $\log(m_{jt})$,  and two boundary knots at the 1st and 99th percentiles of $\log(m_{jt})$. These quantiles are computed
    separately for each insurance-status group.}
  
    A notable feature of the empirical distribution of the OOP ratio $OOP_{jt}/m_{jt}$ is that it is highly right-skewed with a mean that substantially exceeds its median. To match this data pattern, it is necessary to specify a disturbance $\xi_{jt}$ with a skewed  distribution. We specify $\xi_{jt}$ as a log-normal random variable shifted to have a mean of zero:
    \[\begin{split}
            \xi_{jt} &= \tilde \xi_{jt} - \E[\tilde \xi_{jt} \mid m_{jt}], \\
            \log\left(\tilde \xi_{jt}\right) &\sim N(\vartheta(m_{jt}), \zeta^2),
            \qquad \vartheta(m_{jt}) = \vartheta_{0} + \vartheta_{1} \log(m_{jt}).
        \end{split}\]
         The dependence of $\vartheta(m_{jt})$ on $m_{jt}$ renders $\xi_{jt}$ heteroskedastic, and hence reflects
  the dependence of the variance of $OOP_{jt}/m_{jt}$ on $m_{jt}$.\footnote{Conditional on $m_{jt}$, $\xi_{jt}$ has mean zero by construction, median $\exp(\vartheta(m_{jt})) \times (1 - \exp(\zeta^2/2)) < 0$, variance $\exp(2\vartheta(m_{jt}) + \zeta^2) \times (\exp(\zeta^2) - 1)$, and skewness $(\exp(\zeta^2) + 2) \times \sqrt{\exp(\zeta^2) - 1}$, which depends only on $\zeta$.}

We estimate the model parameters by GMM, separately on the exchange-insured and uninsured subsamples. The moments match the following quantities in the data and in the model's predictions: (i) the mean, median, and width of the interquartile range of $OOP_{jt}/m_{jt}$ within twelve utilization groups, which are the bottom nine deciles of utilization $m_{jt}$ and the top decile split at the 95th and 99th percentiles of utilization; (ii) the covariance between $OOP_{jt}/m_{jt}$ and log relative income $\log(\tilde y_{jt})$; and (iii) the mean of $OOP_{jt}/m_{jt}$ within each of the four highest utilization groups, computed separately for consumers with incomes below and above 300\% of the FPL. To limit the influence of outliers, we winsorize the ratio $OOP_{jt}/m_{jt}$ at its 98th percentile and apply the same threshold to the data and to the model's predictions when computing moments. We weight each moment by the inverse of its sampling variance.

 \begin{table}[h!]
      \caption{Estimates of OOP-ratio model}
      \label{tab:oop_estimates}
              \begin{center}

              \begin{subfigure}{0.5\textwidth}
              \centering
                          \caption{Exchange insured}
                              \begin{filecontents*}{presentation_exhibits_postVA3/OOP_estimates_insured_dec10_nog1.csv}
est,se,var
-2.903,\footnotesize(0.343),$\kappa_0$
0.193,\footnotesize(0.712),$\kappa_{m1}$
-2.669,\footnotesize(0.424),$\kappa_{m2}$
0.534,\footnotesize(0.232),$\kappa_{y}$
0.007,\footnotesize(0.499),$\kappa_{ym1}$
1.166,\footnotesize(0.316),$\kappa_{ym2}$
2.401,\footnotesize(0.578),$\vartheta_0$
-0.116,\footnotesize(0.032),$\vartheta_1$
0.266,\footnotesize(0.142),$\zeta$
\end{filecontents*}
\csvreader[tabular=l | r r ,
                     table head = \hline
                         Coefficient & Estimate & SE  \\ \hline,
                  late after last line=\\\hline]
              {presentation_exhibits_postVA3/OOP_estimates_insured_dec10_nog1.csv}
              {var = \var, est = \est, se = \SE}
               {\var & \est & \SE}
              \end{subfigure}%
              \begin{subfigure}{0.5\textwidth}
              \centering
                 \caption{Uninsured}
                              \begin{filecontents*}{presentation_exhibits_postVA3/OOP_estimates_uninsured_dec10_nog1.csv}
est,se,var
-1.273,\footnotesize(0.297),$\kappa_0$
-1.779,\footnotesize(0.505),$\kappa_{m1}$
-1.869,\footnotesize(0.364),$\kappa_{m2}$
0.216,\footnotesize(0.179),$\kappa_{y}$
1.051,\footnotesize(0.357),$\kappa_{ym1}$
-0.032,\footnotesize(0.239),$\kappa_{ym2}$
2.006,\footnotesize(0.296),$\vartheta_0$
-0.187,\footnotesize(0.031),$\vartheta_1$
0.664,\footnotesize(0.205),$\zeta$
\end{filecontents*}
\csvreader[tabular=l | r r ,
                     table head = \hline
                         Coefficient & Estimate & SE  \\ \hline,
                  late after last line=\\\hline]
              {presentation_exhibits_postVA3/OOP_estimates_uninsured_dec10_nog1.csv}
              {var = \var, est = \est, se = \SE}
               {\var & \est & \SE}
              \end{subfigure}

              \end{center}

        \medskip
        \footnotesize
        
     Notes: The table presents estimates of the OOP model of equation \eqref{eq:OOPspec}, which we estimate separately for exchange-insured and uninsured panelists. The $\kappa_{m1}$ and $\kappa_{m2}$ parameters are the coefficients on the two basis functions of the natural cubic spline in log utilization. The $\kappa_{ym1}$ and $\kappa_{ym2}$ parameters are the corresponding coefficients of the spline in log
  utilization that governs the income slope. Standard errors are analytical, based on the asymptotic variance of the simulated-moments estimator.
  \end{table}

\begin{figure}[ht]
  \caption{Fit of the distribution of the OOP ratio by utilization decile}
  \label{fig:oop_fit_boxes}

      \begin{subfigure}{0.49\textwidth}
      \centering
      \caption{Exchange insured}
      \includegraphics[width=\textwidth]{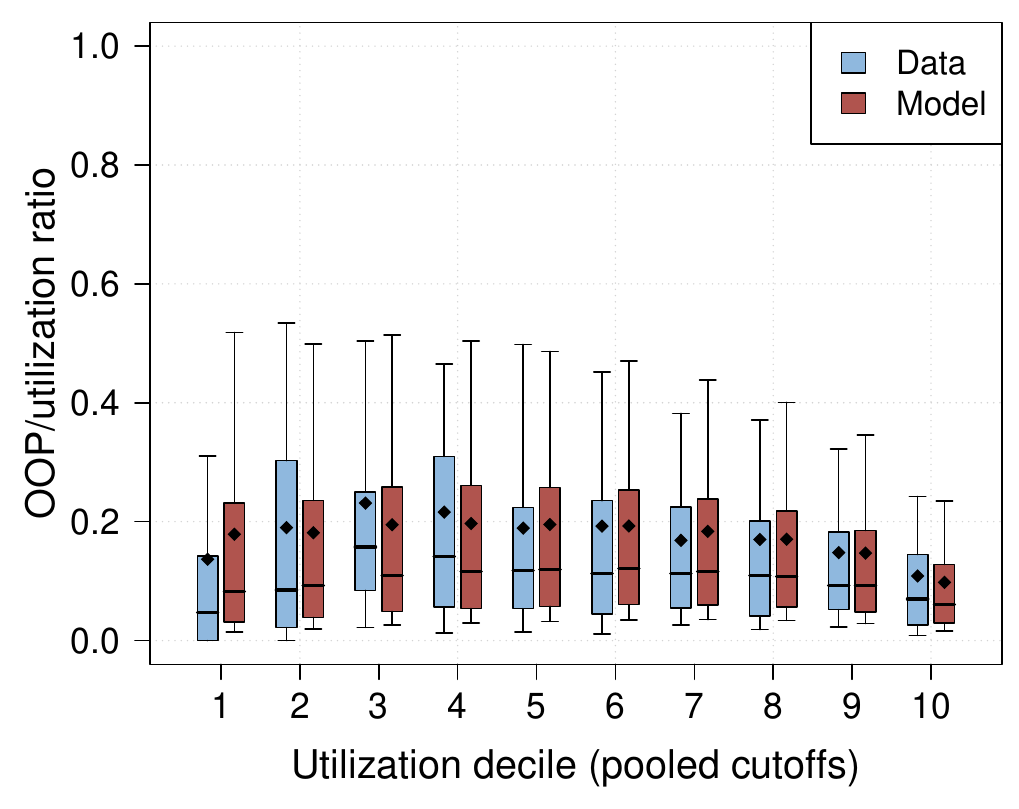}
      \end{subfigure}%
      \begin{subfigure}{0.49\textwidth}
      \centering
      \caption{Uninsured}
      \includegraphics[width=\textwidth]{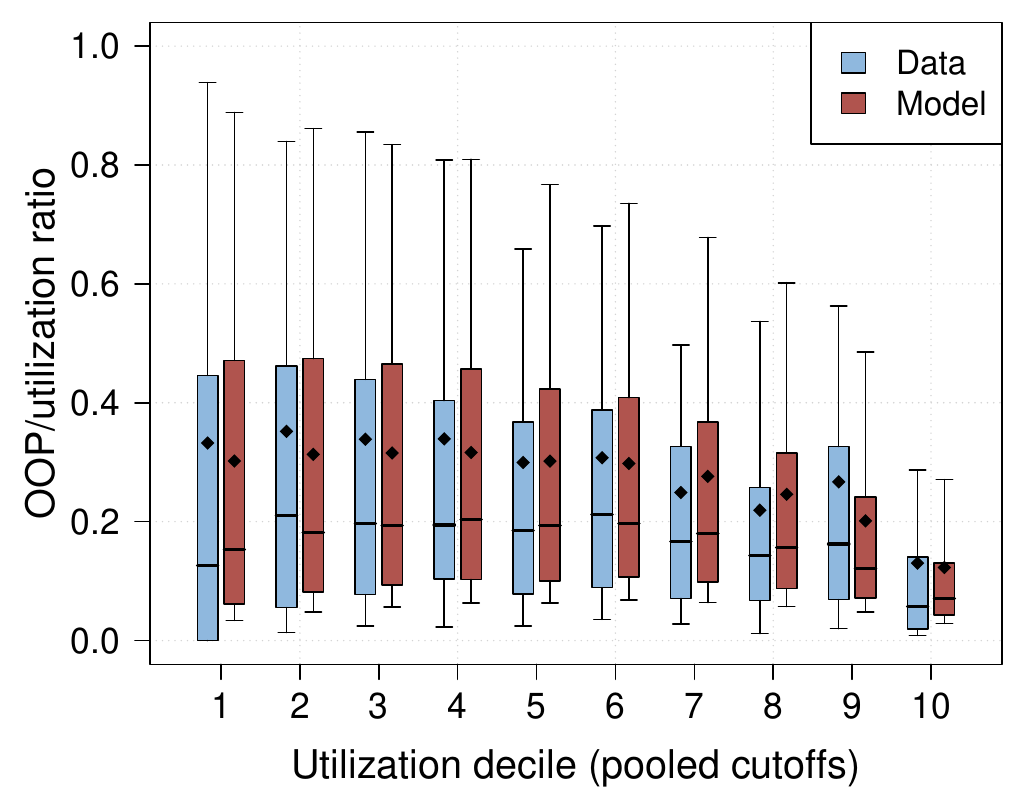}
      \end{subfigure}

    \medskip
    \footnotesize

Notes: This figure compares the distribution of the ratio of OOPs to utilization in the data with that implied by the estimated model, by decile of utilization in the pooled sample. Boxes span the  interquartile range, horizontal bars mark the median, diamonds mark the mean, and whiskers extend to the  10th and 90th percentiles. The ratio is winsorized at its 98th percentile within each insurance-status group.

  \end{figure}

\paragraph{Estimates.}
Table~\ref{tab:oop_estimates} reports the parameter estimates. For both the exchange-insured and the uninsured, the positive $\kappa_{y}$ parameters indicate that OOPs increase in income, as expected, due to cost sharing for the insured and uncompensated care for the uninsured. Given that the other parameters are not directly interpretable, we discuss the estimates in the context of Figure \ref{fig:oop_fit_boxes}, which displays the distribution of the $OOP_{jt}/m_{jt}$ ratio by utilization decile for the model and sample data. In particular, the figure shows the 10th--90th percentile range, the interquartile range, the mean, and the median within each decile for each insurance-status group. The model captures that the uninsured face OOPs that are generally higher than those of the insured, although the difference dissipates at higher levels of utilization; within the top decile of utilization, OOPs constitute an average of \OOPShareTopDecileIns\% of utilization for the insured and \OOPShareTopDecileUnins\% for the uninsured under the estimated model.  Moreover, the uninsured face greater variance in OOPs than the insured. For both insurance-status groups, the mean of  $OOP_{jt}/m_{jt}$ is consistently above its median on account of skewness. The model fits the data well.

\begin{figure}
        \caption{Predicted OOPs by utilization and income}
        \label{fig:compareOOPs}
        \begin{center}
            \includegraphics[width=0.4\textwidth]{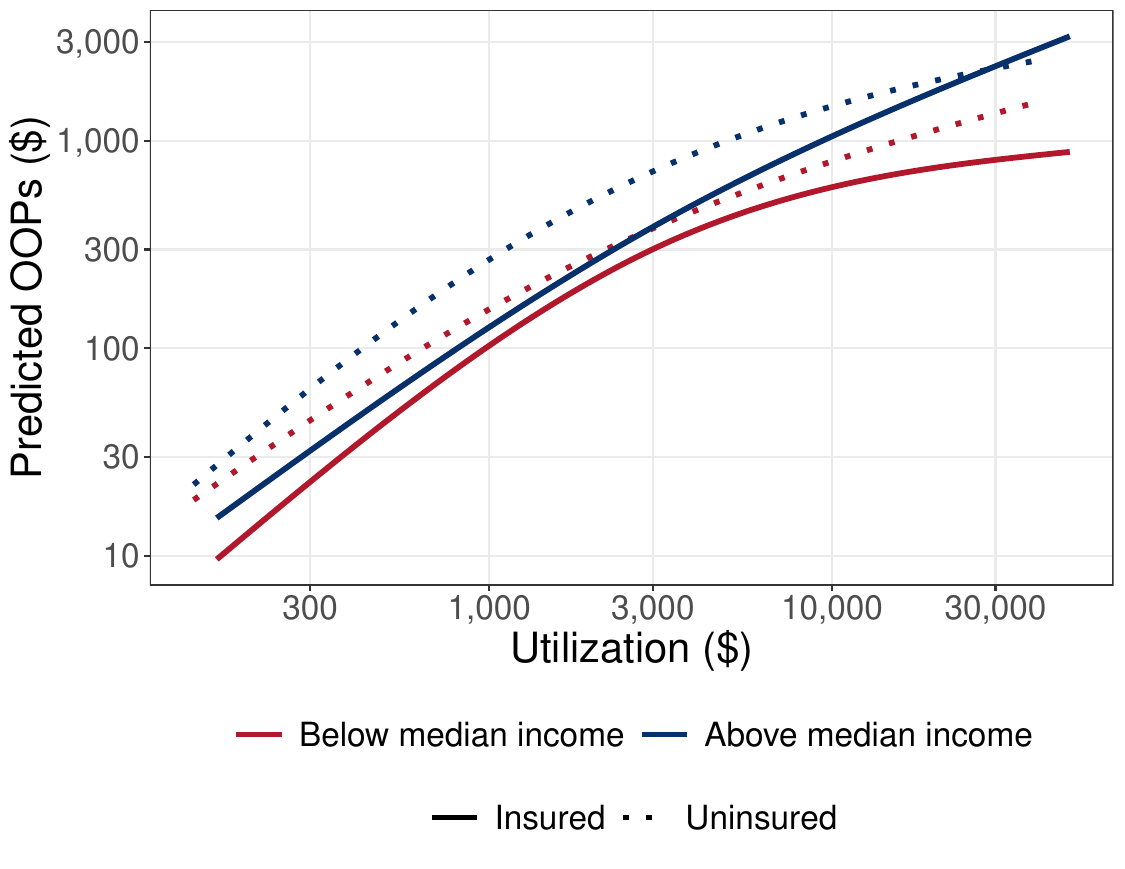}
        \end{center}

      \medskip
      \footnotesize

      Notes: The figure plots the model-implied median OOP as a function of medical utilization, on logarithmic axes, for insured and uninsured consumers with income above and below the median. Each line is evaluated at the mean income of its income group.
    \end{figure}

 Figure \ref{fig:compareOOPs} illustrates how the conditional median of OOPs varies with utilization, income, and insurance status under our estimates. Each of the four curves plots median predicted OOPs as a function of utilization for insured or uninsured consumers with incomes below or above the median, evaluated at the mean income of the group. The figure shows that OOPs rise with income and that the uninsured pay more out of pocket than the insured over most of the range of utilization. Among consumers with above-median incomes, this gap narrows as utilization rises, whereas among consumers with below-median incomes it persists throughout.

\subsection{Step~4: Choice model}
\label{sec:est-step4}

Consumer $j$ purchases insurance according to the decision rule  $I^*_{jt}(\cdot)$ defined in Section \ref{subsec: consumers}. As described there, we allow $\mu_{jt}$ to depend on the consumer's age $a_{jt}$ and income relative to the FPL, $\tilde y_{jt}$. Specifically, it depends on whether the consumer is high- or low-income (above or below 300\% of the FPL) and above or below age 45, giving rise to four possible values: $\mu_{\text{low/young}}$, $\mu_{\text{low/old}}$, $\mu_{\text{high/young}}$, and $\mu_{\text{high/old}}$. The non-pecuniary taste $z_{jt}$ is a linear function of income, census region, and year, with coefficients $\psi$, in addition to an intercept.

 We assume that consumers' risk aversions match those estimated in \citet{handel2015equilibria}, who use data on
  medical claims and insurance plan choices from a large employer to estimate
  a model of CARA risk preferences. In particular, we adopt the ``Robustness 3'' specification of their
  Table 2, under which consumer $j$'s risk aversion takes the form
  $\gamma_{jt} = \gamma_0 + \gamma_{\text{age}}a_{jt} + \tilde\gamma_j$, where $a_{jt}$
  designates age and $\tilde\gamma_j \sim N(0, \sigma^2_\gamma)$; their estimates are
  $\gamma_0 = 2.54 \times 10^{-4}$,
  $\gamma_{\text{age}} = 3.99 \times 10^{-6}$, and
  $\sigma_\gamma = 1.20 \times 10^{-4}$.\footnote{\citet{handel2015equilibria} allow managers and non-managers at the firm they study to have
  different intercepts $\gamma_0$ in their Robustness 3 specification. We use
  the intercept for non-managers in our analysis.} We use their Robustness~3
  specification because their other specifications involve variables that are
  not present in MEPS. The estimates imply that a 45-year-old consumer with
  mean risk aversion would be indifferent between accepting and rejecting a
  50--50 gamble in which they win \$1{,}000 or lose \$695.
  
We estimate the choice model using a minimum distance estimator that combines elements of indirect inference and the simulated method of moments. The sample is that of exchange-eligible panelists defined in Section~\ref{sec:eligibility}.
  The sample pools the second
  years of the panels beginning in 2014 through 2018 so that choices are
  observed for 2015--2019, leading to \NEstSample{} panelist-years (see Online Appendix Table \ref{tab:summary_stats} for summary statistics).

  We match
  participation rates and regression coefficients computed identically in
  the data and in simulations of the model.

 We decompose the residual health shock $\varepsilon_{jt}$ (with variance $\sigma_{jt}^2$) in the health-risk model into two independent random variables: a component $\varepsilon^0_{jt}$ that the consumer observes prior to making the insurance decision and a component $\varepsilon^1_{jt}$ that is realized only after the decision is made, so that $\varepsilon_{jt}=\varepsilon^0_{jt}+\varepsilon^1_{jt}$, where 
\begin{equation*}
    \varepsilon^0_{jt} \sim N(0, \mathscr{s}_{jt} \times \sigma_{jt}^2) \hspace{5mm} \text{and}
    \hspace{5mm}\varepsilon^1_{jt} \sim N(0, (1 - \mathscr{s}_{jt}) \times \sigma_{jt}^2).
\end{equation*} 
We estimate the parameter $\mathscr{s}_{jt}\in [0, 1]$, which captures the extent to which the consumer has private information about their future health at the time of choice (i.e., beyond observable demographics and prior diagnostics captured in the risk score $\lambda$). 
We allow $\mathscr{s}_{jt}$ to depend on the consumer's gender and age group (above or below age 45), thus taking one of four values:
$\mathscr{s}_{\text{male/young}}$,
$\mathscr{s}_{\text{male/old}}$,
$\mathscr{s}_{\text{female/young}}$, and
$\mathscr{s}_{\text{female/old}}$.
The rationale for allowing $\mathscr{s}_{jt}$ to vary by gender and age is that a need for care related to pregnancy and childbirth---which is concentrated among younger women---likely constitutes an important source of private information.
Indeed, among exchange-eligible women aged 25--44, pregnancy, childbirth, and fertility care account for \PregShareWomenYoung\% of total medical expenses, but less than 0.1\% for older women and for men.\footnote{We compute this share from the MEPS condition--event link files, which assign to each medical event the corresponding panelist's associated medical conditions. In making the calculation, we treat expenses for events linked to more than one condition by splitting the expenses equally across these conditions; assigning instead the full amount to any event carrying a pregnancy-related link increases the share for women under 45 years old by \PregShareAnyAddPP{} percentage points.} 

For each panelist we draw 10 values of $\varepsilon^0_{jt}$ and ten values of risk aversion $\gamma_{jt}$ to evaluate (\ref{eq: optimal insurance decision static}) by simulation.

\paragraph{Moments.}
We estimate the model parameters $(\{\mathscr{s}\},\{\mu\},\{\psi\},\phi)$ on the second-year insurance decisions in
MEPS (using first-year diagnostics as predetermined) by matching the
following data features:

\begin{enumerate}
    \item Chiappori--Salani\'{e} \citep{chiappori2000testing} style selection
        coefficients: the coefficients $b_1$ in the Poisson
        quasi-maximum-likelihood regression
        \begin{equation}\label{eq:e0_moment}
            \log\left(\E[m_{jt} \mid \mathbf{1}\{\text{insured}\}_{jt}, w_{jt}]\right)
            = b_0 + b_1\,\mathbf{1}\{\text{insured}\}_{jt}
              + w_{jt}'\beta,
        \end{equation}
        with $w_{jt}$ controlling for the risk score $\lambda_{jt}$, log
        relative income, year, and region. To limit the influence of the
        utilization tail, we winsorize $m_{jt}$ at its survey-weighted 95th
        percentile, applying the same threshold to the data and to the model's
        simulated utilization. We estimate this regression separately for four
        age/gender groups (men and women, below and above age~45), yielding
        four moments. These coefficients target the degree of selection on the
        component $\varepsilon^0_{jt}$ of the health shock that is private to
        the consumer at the time of choice, as governed by the group-specific
        $\mathscr{s}$ parameters.

   \item The coefficient on the mandate penalty in the least-squares regression
    \begin{equation}
    \mathbf{1}\{\text{insured}\}_{jt}=b_0+b_1\,\ell_{jt}+w_{jt}^{\prime}\beta+u_{jt},
    \label{eq:mandate_first}
    \end{equation}
    with $w_{jt}$ controlling for year, ten-year age group, log income relative to the FPL, and the risk score $\lambda_{jt}$. This moment targets the non-compliance
    coefficient $\phi$ on the mandate.

\item Participation rates by income group, census region, and year, which
target the income/region/year-based tastes in $z_{jt}$.
  \item Participation by quartiles of the risk score $\lambda_{jt}$ within each of four cells defined by income and age: high- versus
  low-income (above or below 300\% of FPL) interacted with older versus younger (above or below age 45). These sixteen moments target
  the cell-specific myopia coefficients, which govern the relationship between $\lambda_{jt}$ and participation.
\end{enumerate}

 We weight each moment by the inverse of its sampling variance. Because the selection coefficients constitute only four of the moments but play a central role in determining the degree of adverse selection in the model, we multiply their weights by ten. This ensures that the model reproduces observed patterns of selection into the  exchanges. Online Appendix \ref{appendix:moments} reports the value of these moments on the estimation sample and as predicted by the estimated model.

\subsection{Identification}
\label{sec:est-identification}

The parameters of the health-risk model in Step~2 and the
conditional OOP distributions in Step~3 are identified directly by the
moments of the utilization and OOP data they target. We therefore
focus the discussion here on the choice-model parameters of Step~4.

\paragraph{Selection on private information.}
The share $\mathscr{s}_g$ of the health-shock variance that consumers in age/gender group $g$ observe at the time of choice is identified by the group-specific Chiappori--Salani\'e coefficients in \eqref{eq:e0_moment}. In our model, utilization does not respond to insurance status (i.e., there is no moral hazard), and tastes and risk aversion are independent of the health shock. Under these assumptions, a positive coverage coefficient conditional on the risk score $\lambda_{jt}$ and the other controls reflects only selection on the privately observed component $\varepsilon^0_{jt}$ of the health shock: consumers with higher draws of $\varepsilon^0_{jt}$ anticipate greater utilization and are more likely to purchase coverage. Thus, the magnitude of each group's coefficient  identifies that group's $\mathscr{s}_g$, with a larger coefficient implying a larger share of the variance of $\e_{jt}$ known to the consumer at the time of choice. In Online Appendix \ref{appendix: moral hazard } we describe a robustness exercise in which we introduce consumer moral hazard as well, calibrated to match experimental estimates. Doing so has only a small impact on our estimates.

\paragraph{Myopia.}
The myopia parameter $\mu$ for each demographic cell (defined by age and income group) is identified from the gradient of participation with respect to the risk score $\lambda_{jt}$ within that cell. When $\mu = 1$, the participation--risk gradient is determined by the conditional OOP distributions and risk aversion, which are fixed in the choice model estimation. We find, however, that participation does not rise as sharply in health risk $\lambda_{jt}$ as the model predicts under $\mu = 1$. The extent to which the model with $\mu = 1$ overpredicts the participation--risk gradient within each demographic cell identifies that cell's $\mu$ parameter, as lower values of $\mu$ flatten this gradient.

\paragraph{Mandate response.}
  The coefficient $\phi$ is identified by the coefficient on the mandate penalty $\ell_{jt}$ in regression \eqref{eq:mandate_first}. Because that regression controls for year effects and income, the  identifying variation in $\ell_{jt}$ comes from the penalty formula's nonlinearity in income, from changes in that formula as the penalty was phased in and later eliminated, and from differences across consumers in household composition and exemption status.

\paragraph{Tastes for insurance.}
The income, region, and year coefficients in $z_{jt}$ are identified
from the average participation rates within the corresponding cells,
after the other parameters have accounted for variation due to
$\lambda$, premiums, and the mandate.

\subsection{Results}
\label{sec:est-results}

\begin{table}[t]
    \caption{Choice-model parameter estimates}
    \label{tab:choice_estimates}
    \begin{center}

        \begin{subfigure}[t]{0.5\textwidth}
            \centering
            \caption{Information, myopia, and mandate}
            \begin{filecontents*}{presentation_exhibits_postVA3/choice_param_table_main.csv}
var,est,se
$\mathscr{s}_{\text{male/young}}$,0.35,(0.08)
$\mathscr{s}_{\text{male/old}}$,0.15,(0.05)
$\mathscr{s}_{\text{female/young}}$,0.40,(0.12)
$\mathscr{s}_{\text{female/old}}$,0.15,(0.06)
\hline $\mu_{\text{low/young}}$,0.64,(0.11)
$\mu_{\text{low/old}}$,0.52,(0.11)
$\mu_{\text{high/young}}$,0.52,(0.07)
$\mu_{\text{high/old}}$,0.79,(0.10)
\hline Mandate coefficient,0.18,(0.02)
\end{filecontents*}
\csvreader[tabular=l | r r,
                table head = \hline Parameter & Estimate & SE \\ \hline,
                late after last line=\\\hline]
            {presentation_exhibits_postVA3/choice_param_table_main.csv}
            {var = \var, est = \est, se = \SE}
            {\var & \est & \SE}
        \end{subfigure}%
        \begin{subfigure}[t]{0.5\textwidth}
            \centering
            \caption{Non-pecuniary tastes for insurance ($z_{jt}$)}
            \begin{filecontents*}{presentation_exhibits_postVA3/choice_param_table_tastes.csv}
var,est,se
$\psi^{\text{inc}}_{\text{1.50-2.00}}$,0.44,(0.11)
$\psi^{\text{inc}}_{\text{2.00-2.50}}$,1.20,(0.10)
$\psi^{\text{inc}}_{\text{2.50-3.00}}$,2.07,(0.13)
$\psi^{\text{inc}}_{\text{3.00-3.50}}$,2.60,(0.18)
$\psi^{\text{inc}}_{\text{3.50-4.00}}$,2.75,(0.18)
$\psi^{\text{inc}}_{\text{4.00-5.00}}$,3.25,(0.19)
$\psi^{\text{inc}}_{\text{5.00+}}$,3.04,(0.28)
\hline $\psi^{\text{year}}_{2016}$,0.54,(0.14)
$\psi^{\text{year}}_{2017}$,0.74,(0.12)
$\psi^{\text{year}}_{2018}$,0.98,(0.09)
$\psi^{\text{year}}_{2019}$,1.28,(0.07)
\hline $\psi^{\text{region}}_{\text{Northeast}}$,-0.38,(0.12)
$\psi^{\text{region}}_{\text{Midwest}}$,-0.66,(0.14)
$\psi^{\text{region}}_{\text{South}}$,-0.64,(0.08)
$\psi^{\text{region}}_{\text{West}}$,-0.62,(0.13)
\end{filecontents*}
\csvreader[tabular=l | r r,
                table head = \hline Parameter & Estimate & SE \\ \hline,
                late after last line=\\\hline]
            {presentation_exhibits_postVA3/choice_param_table_tastes.csv}
            {var = \var, est = \est, se = \SE}
            {\var & \est & \SE}
        \end{subfigure}

    \end{center}

    \medskip
    \footnotesize

    Notes: Panel (a) reports the share $\mathscr{s}$ of the variance of the health shock that the consumer observes when choosing insurance, by gender and age group (below or above age 45); the weight $\mu$ that the consumer places on out-of-pocket expenses relative to premiums, by income group (below or above 300\% of the FPL) and age group; and the coefficient on the mandate penalty. Panel (b) reports the coefficients $\psi$ of the non-pecuniary taste for insurance $z_{jt}$. Bootstrap standard errors appear in parentheses.
\end{table}

Table~\ref{tab:choice_estimates} reports the parameter estimates of
the choice model. Several findings
deserve emphasis.

First, the model implies that the share $\mathscr{s}_{jt}$ of the variance of the health
shock that is observed by the consumer at the time of choice ranges from
\ShareEzeroMin\ to \ShareEzeroMax. It is higher for consumers under 45 than for older consumers, and highest for young women, who may hold private information related to pregnancy. The estimated magnitudes are consistent with substantive but not overwhelming adverse selection on information observed by consumers but not insurers. Furthermore, the estimates imply that, across consumers in the estimation sample,  \VarShareLambda\% of the variance of the health state $h_{jt}$ owes to variation in the risk score $\lambda_{jt}$, which is based on observed  diagnostics and demographics, \VarShareEzero\% owes to private information  $\e^0_{jt}$, and \VarShareEone\% owes to the ex-post health shock $\e^1_{jt}$.

Second, consistent with the literature, we find substantial myopia, with a dollar of OOPs only counting between \MyopiaMin{} and \MyopiaMax{} of a dollar of premiums.  High-income older consumers are the least myopic group.

Third, non-pecuniary tastes for insurance, captured by $z_{jt}$, are generally positive. For most consumers, non-pecuniary factors \textit{favored} insurance purchase over and above the financial benefits. The mean of $z_{jt}$ is \$\ZMeanEst{} and its standard deviation is \$\ZSDEst. This is consistent with the uninsured incurring costs to secure uncompensated care (effort costs and/or worsened credit scores), with the insured receiving higher-quality medical care (conditional on our utilization measure), or with both.\footnote{In Online Appendix \ref{appendix:WTP}, we examine model-free evidence that provides bounds on consumers' willingnesses to pay for insurance. Those bounds indicate that a substantial fraction of consumers, including those who were very healthy, had a willingness to pay consistent with our estimates of $z_{jt}$.} The taste for insurance increases with income, which could reflect liquidity constraints among lower-income consumers or a greater willingness to pay among higher-income consumers for the higher-quality care that the insured receive. It also grew over the sample period, as information about the exchanges spread and operational frictions declined. We do not find a significant difference in $z_{jt}$ across geographic regions. When we consider replacing uncompensated care with formal insurance in Section \ref{subsec:formalUC}, we do so in part by eliminating this non-pecuniary preference for exchange insurance.

Fourth, the estimated mandate coefficient implies that consumers respond to the penalty as if they faced only \MandateCoefPct\% of its statutory amount. This estimate, which is based on revealed preference, is close to the \MandateCollectedPct\% of penalties owed that the IRS collected in 2015 according to our calculation in Section \ref{sec:IM}.

 \begin{figure}[t]
    \caption{Fit of the choice model}
    \label{fig:choice_fit}

    \begin{center}
    \begin{subfigure}[t]{0.32\textwidth}
    \centering
    \caption{Participation by age}
    \includegraphics[width=\textwidth]{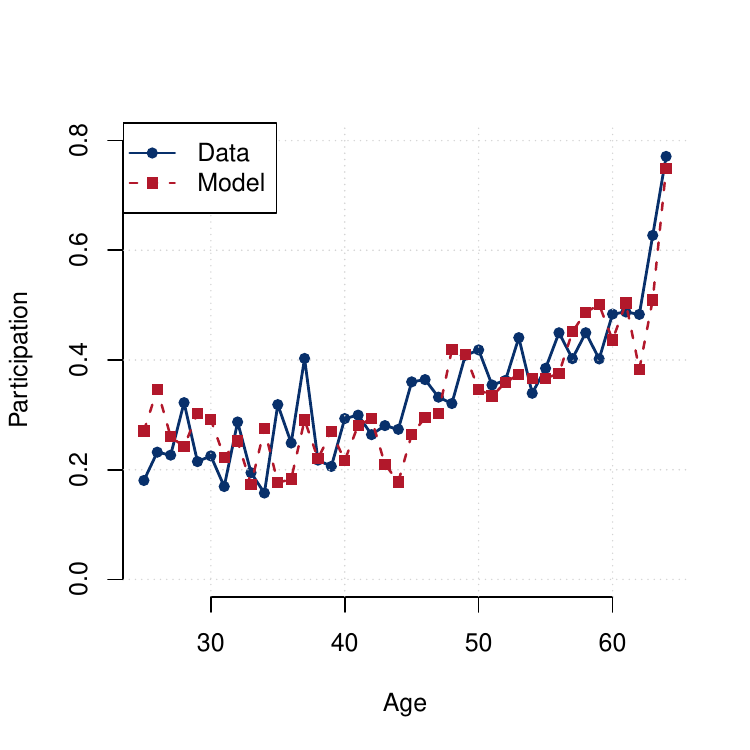}
    \end{subfigure}\hfill
    \begin{subfigure}[t]{0.32\textwidth}
    \centering
    \caption{Participation by risk score $\lambda_{jt}$}

  \includegraphics[width=\textwidth]{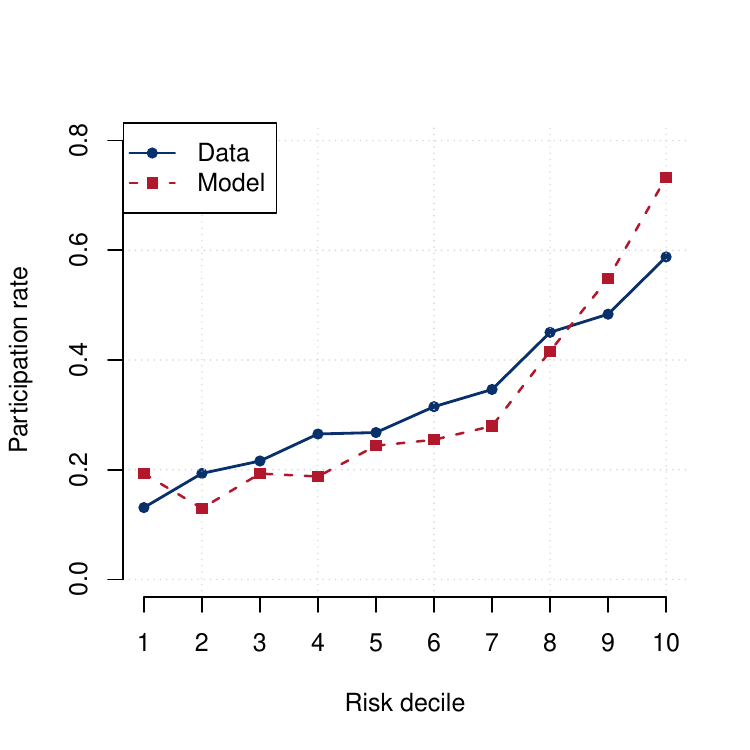}
    \end{subfigure}\hfill
    \begin{subfigure}[t]{0.32\textwidth}
    \centering
    \caption{Participation by gender}
    \includegraphics[width=\textwidth]{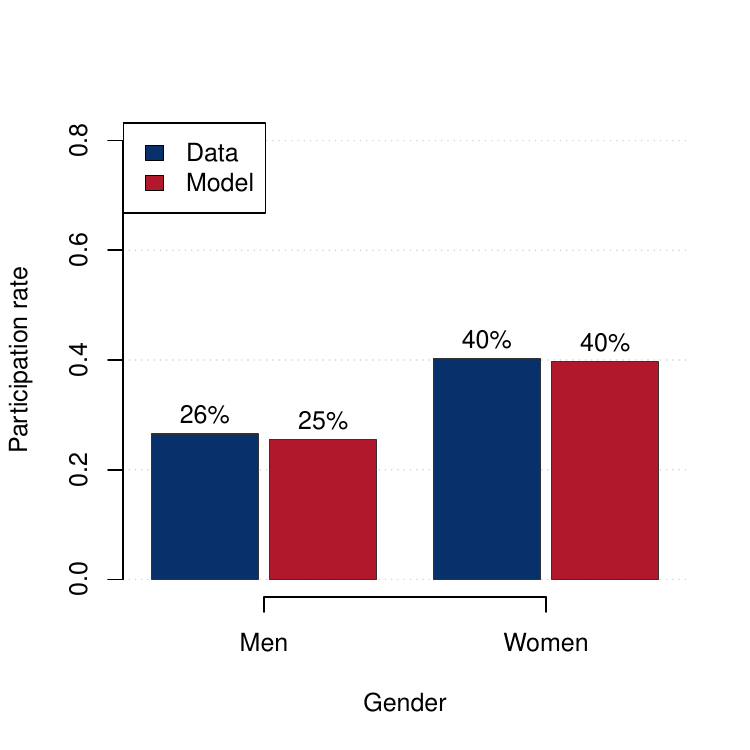}
    \end{subfigure}
    \end{center}

    \medskip
    \footnotesize

    Notes: Each panel compares observed and model-predicted exchange participation rates in the choice
  model sample: in panel (a) by age; in panel (b) by decile of the risk score $\lambda_{jt}$; and in panel (c)
  separately for men and women, pooled across ages.
  \end{figure}

\paragraph{Fit.}
Figure \ref{fig:choice_fit} compares the participation rates predicted by the model to those observed in the data, by age, by decile of the risk score $\lambda_{jt}$, and by gender. Participation rates by age (panel (a)) are only coarsely targeted by an estimation moment (based on whether a consumer is over or under age 45), yet are matched closely by the estimated model. The model also reproduces the increase in participation with the risk score (panel (b)). The fit by gender (panel (c)), which is not targeted by an estimation moment, is strong.

\subsection{Out-of-sample check: Enhanced subsidies}
\label{sec:est-oos}

Another test of the model is provided by the enhanced premium subsidies passed into law in 2021 as part of the federal response to the COVID-19 pandemic. The enhanced subsidies considerably expanded the income range over which consumers received subsidies and reduced the post-subsidy premium for those who already received them, as summarized in Table~\ref{tab:enhanced_subsidies}. According to CMS, average monthly effectuated enrollment on the ACA exchanges rose from 9.8 million in 2019 to 21.0 million in 2024, an increase of $2.14\times$.\footnote{Centers for Medicare \& Medicaid Services, \textit{Full Year Effectuated Enrollment Tables, 2016--2024} and \textit{Effectuated Enrollment: Early 2025 Snapshot and Full Year 2024 Average}.} Feeding the new subsidy schedule into our estimated model---holding all other parameters fixed---yields a predicted increase in participation of $\RatioEnh\times$, in line with the realized response.

\begin{table}[t]
\centering
\caption{Subsidized premiums as a share of income: baseline vs.\ enhanced}
\label{tab:enhanced_subsidies}
\begin{tabular}{lll}
\hline\hline
Income (\% of FPL) & Baseline & Enhanced \\ \hline\hline
Under 150\%    & 2--4\%       & 0\%       \\
150--200\%     & 4--6.3\%     & 0--2\%    \\
200--250\%     & 6.3--8.05\%  & 2--4\%    \\
250--300\%     & 8.05--9.5\%  & 4--6\%    \\
300--400\%     & 9.5\%        & 6--8.5\%  \\
Over 400\%     & No cap       & 8.5\%    \\ \hline\hline
\end{tabular}
\end{table}

\section{Factors affecting participation} \label{sec: participation analysis}

In this section, we conduct two analyses to assess the importance of various factors affecting exchange participation. In Section \ref{subsec:impediments to participation}, we conduct a ``horse race'' among frictions, counterfactually eliminating each of uncompensated care, myopia, and adverse selection to see which has the largest effect on participation. In Section \ref{subsec: ACA policies and participation}, we examine the impact of two key financial inducements in the ACA, premium subsidies and the mandate. We begin in Section \ref{subsec: counterfactual sample} by describing how we conduct our counterfactual analyses.

\subsection{Construction of simulated population} \label{subsec: counterfactual sample}

Throughout the counterfactual analysis, we simulate the 2019 market. To do so, we assign every consumer the 2019 value of the year-specific preference shifter; we impose that year's policy environment (which lacks a mandate penalty) in the baseline regime; and we compute exchange equilibria on a subsample including  panelists whose second year in MEPS was either 2018 or 2019 (we also include 2018 here to limit the impact of sampling variation).\footnote{There are \NCFPanelTwentyThree{} panelists in the choice sample whose second year in MEPS was 2019 and \NCFPanelTwentyTwo{} whose second year was 2018.} We hold the exchange-eligible population fixed and thus abstract from movements between employer and exchange coverage that could alter the exchange risk pool \citep{dickstein2024market}.
To introduce heterogeneity in risk preferences and private information,
  we replicate each panelist 10 times and give each replicate independent
  draws of the risk-aversion coefficient $\gamma_{jt}$ and of the
  private health risk shock $\e^0_{jt}$ from their respective distributions
  in Section \ref{sec:est-step4}.

\subsection{Impediments to participation (the ``horse race'' among frictions)}\label{subsec:impediments to participation}

In this section, we examine the implications of our estimates for the role that three frictions---myopia, uncompensated care, and adverse selection---play in reducing exchange participation among eligible consumers. To do so, we simulate what equilibrium would be in each of their absences and compare the impacts on participation. Table \ref{tab:decomposition} shows the results.

\begin{table}[h!] 
    \caption{Participation rates (\%) upon friction elimination}
    \label{tab:decomposition}

    \begin{center}
            \begin{filecontents*}{"presentation_exhibits_postVA3/decomp_table_national_4cell.csv"}
regime,current,risk,lineflag
Baseline,32.5,75.3,1
No myopia,47.9,84.7,0
No uncompensated care,84.1,97.2,1
Neither,91.4,98.9,0
\end{filecontents*}
\csvreader[tabular = l | c c, 
                       table head = \hline \hline 
                      \multirow{2}{*}{Regime} & 
                      Current regime & Risk-based  \\ 
                       & (no penalty) & pricing \\
                      \hline\hline,
                       late after line=,
                        after line=\ifthenelse{\equal{\lineflag}{1}}{\\ \hline}{\\},
                        table foot = \vspace{-12pt}  \\ \hline\hline]{"presentation_exhibits_postVA3/decomp_table_national_4cell.csv"}
                       {regime = \var, current = \BL, risk = \RP,
                       lineflag = \lineflag}
                       {\var & \BL & \RP}
            \end{center} 
    \medskip
    \footnotesize

    Notes: This table provides participation
    rates in percentage terms
    under regimes eliminating various combinations of
    the myopia and uncompensated care
    frictions. The first column provides 
     rates for the current
    regime with community rating whereas
    the second column provides 
    rates under risk-based pricing in which pricing can be based on the (observable) risk score $\lambda$.
    
\end{table}

The column labeled ``Current regime (no penalty)'' in Table \ref{tab:decomposition} describes how the removal of each of myopia and uncompensated care affects exchange participation rates starting from a baseline ACA regime under partial community rating featuring current levels of premium subsidies, cost-sharing,  and no mandate penalty. In this baseline, \PartBase\% of eligible consumers purchase exchange insurance (closely matching the actual 2019 participation rate).

Eliminating myopia---setting $\mu_{jt} = 1$ so that consumers weight OOPs dollar-for-dollar with premiums---raises participation from \PartBase\% to \PartNoMyopia\%. By contrast, the effect of eliminating uncompensated care, by making consumers bear the full cost of their medical care, would be considerably greater, raising participation to \PartNoUC\%.\footnote{Our model places no lower bound on consumption, but consumption is negative in only \NegConsNoUC\% of realizations in the equilibrium without uncompensated care. Under a consumption floor at 138\% of the FPL, participation is \PartBaseFloor\% at the baseline and \PartNoUCFloor\% without uncompensated care; see Online Appendix \ref{appendix:consumption floor}.}
 (Removing both frictions together yields \PartNoFrictions\%.) Thus, among the frictions operating within the ACA's community-rating regime, uncompensated care is the primary impediment to exchange participation.\footnote{Another way to measure the difference is to calculate the fraction of uncompensated care that would need to be eliminated to match the participation rate that results when myopia is eliminated: that fraction is \UCFracMatchNoMyopia.}

The second column in Table \ref{tab:decomposition}, labeled ``Risk-based pricing,'' describes a similar exercise conducted under the alternative assumption of risk-based pricing, which removes the adverse selection caused by community rating. Specifically, we assume that insurers can price based on the observed risk score $\lambda_{jt}$ but cannot price based on the health status information that only the consumer observes, $\varepsilon^0_{jt}$. Thus, adverse selection on unobservables persists.

Were there no frictions at all (including no uncompensated care, no myopia, no adverse selection, no distaste for insurance, and no insurer markups---as in the classic textbook insurance setting), participation in the presence of premium subsidies, cost sharing, and a mandate penalty would be 100\%. Table \ref{tab:decomposition} shows that with risk-based pricing we estimate that participation in the absence of both myopia and uncompensated care would be \PartNoFrictionsRP\% (note the model still features insurer markups, a distaste for insurance among some consumers, and private information). This participation rate compares to a rate of \PartBaseRP\% when both frictions are present. Two primary conclusions emerge from this.   First, the reduction in participation due to the adverse selection introduced by community rating falls between the reductions due to uncompensated care and myopia. Second, myopia and uncompensated care continue to depress participation under
  risk-based pricing, though less strongly than under community rating.\footnote{Adverse selection could still be a large problem for the choice between plans of different actuarial values, as shown in \citet{handel2015equilibria}.} 

\subsection{Impacts of ACA policies on participation} \label{subsec: ACA policies and participation}

The ACA included several provisions aimed at encouraging exchange participation, the most notable among them being premium subsidies and the individual mandate penalty. In this section, we investigate the impacts of these two policies in offsetting the identified frictions.\footnote{Cost-sharing reductions (CSRs) were also intended to expand coverage by lowering OOPs for low-income enrollees. However, they were small relative to premium subsidies. In fiscal year 2017, federal spending on CSRs was \$7 billion, compared with \$34 billion on premium tax credits \citep{cbo2017subsidies}.}

Table \ref{tab:policy_effects} presents the results. The current situation with subsidies but no mandate is shown in the second row of the ``Baseline'' column and has a participation rate of \PartSubsNoMandate\% (matching Table \ref{tab:decomposition}). Adding the mandate penalty under the 2018 schedule  raises participation only by \EffectMandate\ percentage points.\footnote{In this counterfactual, we apply the 2018 penalty schedule for a single filer to each consumer's household income, without the exemptions or the individualized adjustment described in Section \ref{sec:IM}.}

Subsidies have a much larger impact on participation than the mandate penalty. The market fully unravels without subsidies, even with a mandate penalty in place. At their current magnitude, premium subsidies roughly offset the friction from uncompensated care. The second column, labeled ``No uncomp.\ care,'' shows that if uncompensated care were unavailable and subsidies were also removed, participation would fall from \PartNoUCSubsNoMandate\% to \PartNoUCNoPolicy\%. This is close to the \PartBase\% at the baseline, in which uncompensated care is present and subsidies are paid.

\begin{figure}[t]
  \begin{minipage}[t]{0.49\textwidth}
    \caption{Unraveling absent subsidies}
    \label{fig:IllustrateUnravel}
    \centering
    \includegraphics[width=0.8\linewidth]{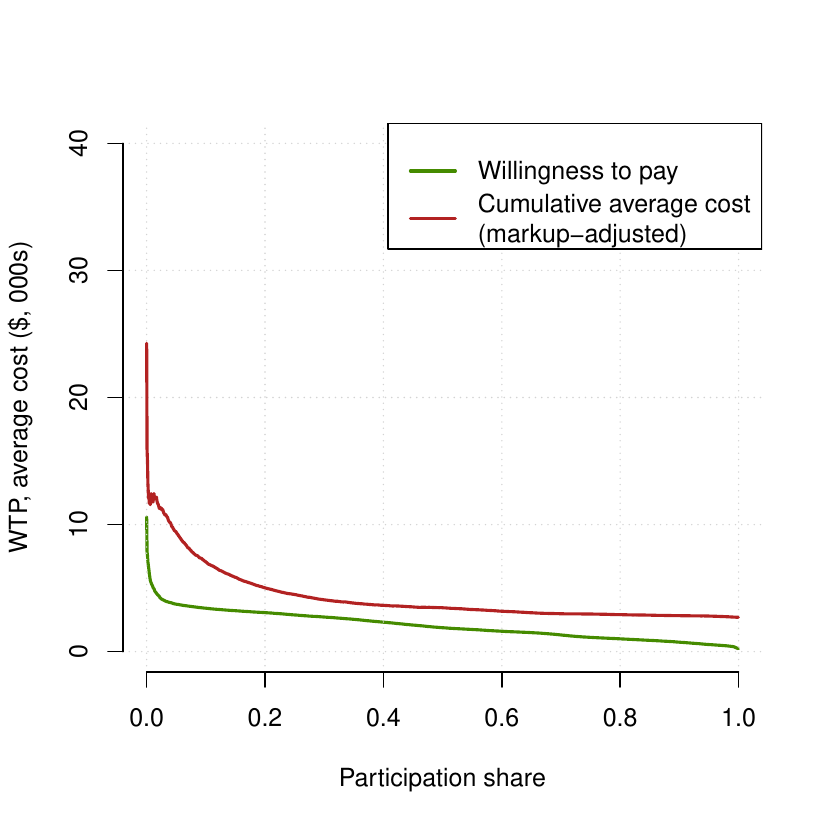}
  \end{minipage}\hfill
  \begin{minipage}[t]{0.49\textwidth}
    \caption{Exchange equilibrium, baseline}
    \label{fig:IllustrateEqm}
    \centering
    \includegraphics[width=0.8\linewidth]{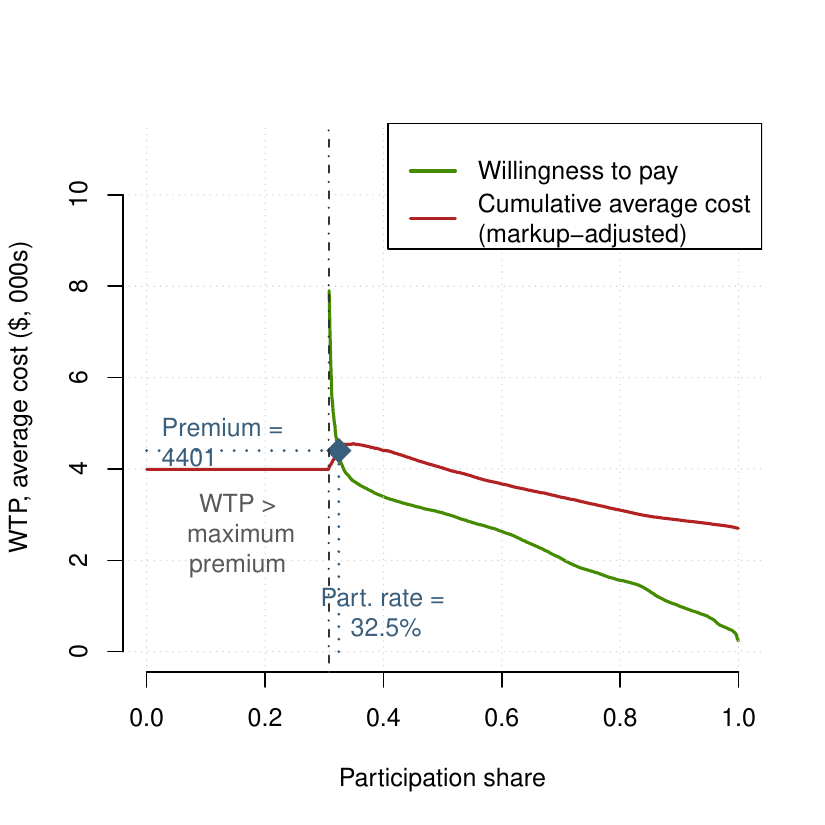}
  \end{minipage}
  \end{figure}

Figure \ref{fig:IllustrateUnravel} illustrates the unraveling by plotting willingness-to-pay and average-cost curves, as in \citet{EFC2010}. Both curves are expressed in terms of the  age-25 premium $p_{25}$, which determines the premiums of all other ages through the regulated age  schedule. The willingness-to-pay curve orders consumers by the highest value of $p_{25}$ at which each  would purchase insurance, which is the consumer's willingness to pay divided by the schedule's factor for  the consumer's age. The average-cost curve reports, for each participation share, the value of $p_{25}$  at which insurers would break even on the consumers participating at that share, given the markup $\tau$ and the participants' ages. Absent subsidies, willingness to pay lies below this break-even premium at  virtually every participation share. Thus, there is no premium at which insurers break even and any consumer buys insurance.

Figure \ref{fig:IllustrateEqm} plots the same curves under the baseline subsidies. Willingness to pay is now the highest age-25 premium at which a consumer would purchase insurance, given that subsidies cap the amount the consumer pays. About \ShareWTPAboveCap\% of consumers face a premium cap below their valuation of insurance and therefore participate at any market premium. The horizontal part of the average-cost curve is the markup-adjusted average cost of insuring them. The remaining consumers value insurance at less than their premium caps, so subsidies do not directly affect their decisions, yet some of them participate in equilibrium. Average cost first rises as the least healthy of these consumers join and then falls with further participation, as adverse selection implies.  The ACA subsidies therefore raise participation in two ways: they lead one group of consumers to participate regardless of the premium, and the low average cost of this group makes the premium acceptable to some consumers whom subsidies do not directly affect.\footnote{\citet{tebaldi2025} studies a closely related spillover in the California exchange, finding that shifting subsidies toward younger, lower-cost consumers would lower premiums for all enrollees while increasing enrollment.}

\begin{table} 
    \caption{Participation rates (\%) by policy regime}
    \label{tab:policy_effects}

    \begin{center}
     \begin{filecontents*}{"presentation_exhibits_postVA3/policy_table_national_IM2018_4cell.csv"}
BL,NU,RP,regime,lineflag
40.2,90.2,80.4,Mandate and subsidies,1
32.5,84.1,75.3,Subsidies without mandate,0
0.0,35.8,58.9,Mandate without subsidies,1
0.0,33.5,56.9,Neither,0
\end{filecontents*}
\csvreader[tabular = l | c c c, 
                table head =  \hline \hline 
       \multirow{2}{*}{Policy regime}  & \multirow{2}{*}{Baseline} & No uncomp.\ & Risk-based \\
         &  & care & pricing \\ \hline\hline,
                           late after line=,
      after line=\ifthenelse{\equal{\lineflag}{1}}{\\ \hline}{\\},
      table foot = \vspace{-12pt}  \\ \hline\hline]{"presentation_exhibits_postVA3/policy_table_national_IM2018_4cell.csv"}
                           {regime = \var, BL = \BL, 
                           NU = \NU,
                           RP = \RP,
                           lineflag = \lineflag}
                           {\var & \BL & \NU & \RP}
            \end{center} 

    \medskip
    \footnotesize
    
    Notes: This table provides participation
    rates in percentage terms
    under regimes with various combinations
    of ACA participation inducement policies.
    These policies are the
    individual mandate penalties (at 2018 levels) and premium
    subsidies. The first column provides 
    rates under the baseline regime with 
    uncompensated care and community rating.
    The second column provides rates under 
    a community-rating 
    regime without uncompensated care.
    The third column provides rates under 
    risk-based pricing with uncompensated care.
\end{table}

Table \ref{tab:policy_effects} reports that, under
risk-based pricing without subsidies or a mandate, 
\PartRPNoPolicy\% of consumers would participate in the exchanges.
Relative to the literature, this result differs from that of \citet{finkelstein2019subsidizing}, who find---in the context of subsidized Massachusetts exchange insurance available to those below 300\% of the FPL---that willingness to pay for insurance does not exceed half of expected costs in the part of their sample for which they can identify willingness to pay. In contrast, \citet{hackmann2015adverse} find that the entire population eligible for a non-subsidized Massachusetts insurance program (which was over 300\% of the FPL) has a willingness to pay exceeding their expected cost to the insurer. In our sample, which includes consumers  both below and above 300\% of the FPL, we find that \ShareWTPCost\% of consumers are willing to pay their expected costs to be insured.\footnote{This number is greater than the participation share under risk-based pricing absent subsidies and the mandate because of the markup $\tau$, which is not abolished under risk-based pricing, and the remaining adverse selection due to private information $\varepsilon^0_{jt}$.}
In Online Appendix \ref{appendix:WTP}, we provide 
model-free evidence that an intermediate share of the population has a willingness to pay exceeding cost.

\section{Analysis of policy changes} \label{sec: policy analysis}

 In this section, we examine two policy changes: the actual enhanced subsidies in place from 2021 to 2025, and a counterfactual replacement of uncompensated care with formal government-provided insurance. For each change, we assess effects on participation and on welfare.  We measure the change in a consumer's welfare by the constant annual payment from the consumer to the government that, combined with the alternative policy, would leave the consumer with the same lifetime
  discounted expected utility as in the status quo (see Online Appendix \ref{sec: consumer welfare measure}).\footnote{We use a paternalistic welfare measure that corrects consumers' myopia by setting $\mu_{jt}=1$. Online Appendix \ref{sec: myopia-respecting welfare results} reports myopia-respecting results.} The aggregate welfare change adds to these payments the changes in government revenue and insurer profits, less the change in uncompensated care costs.

\subsection{Enhanced subsidies} \label{subsec: expanded subsidy welfare analysis}

In Section \ref{sec:est-oos}, we showed that our model closely predicts the increase in exchange participation that followed the enhanced subsidies in place from 2021 to 2025. Here we turn to their welfare effects, which Table \ref{tab:enhance} reports.\footnote{Our analysis should be viewed as capturing the welfare effects once participation fully adjusts; in reality, it took several years for participation to reach its 2024 level after the enhanced subsidies were enacted.} The enhanced subsidies raise exchange participation from \PartBase\% to \PartEnh\%, causing the age-25 premium to fall from \$\PremBase\ to \$\PremEnh. Average consumer welfare per exchange-eligible consumer rises by \$\ConsWelfEnh\ per year. While the government deficit increases by an average of \$\GovIncreaseEnh\ per consumer per year, insurer profit rises by an average of \$\ProfitIncreaseEnh\ and average uncompensated care costs fall by \$\UCFallEnh. Thus, each dollar of additional government expenditure on subsidies reduces uncompensated care costs by \$\UCPerSubsidyDollarEnh. Overall, the enhanced subsidies raise aggregate welfare by \$\TotalWelfEnh\ per exchange-eligible consumer per year.\footnote{Under a welfare measure that respects consumers' myopia, the enhanced subsidies raise consumer welfare by \$\ConsWelfEnhNeutral\ and aggregate welfare by \$\TotalWelfEnhNeutral\ per consumer per year; see Online Appendix Table \ref{tab:enhance_neutral}.} It would take a marginal cost of public funds (net of the dollar raised) above \CostOfFundsEnh\% to make enhanced subsidies reduce aggregate welfare.

  \begin{table}[h!]
      \caption{Effects of enhanced subsidies}
      \label{tab:enhance}
      \begin{center}
          \begin{filecontents*}{"presentation_exhibits_postVA3/enhanced_welfare_table.csv"}
metric,Baseline,Enhanced
Participation rate (\%),32.5,67.5
Age-25 premium (\$),4401,3359
Consumer welfare (\$),0,926
Insurer profit (\$),494,728
Government budget (\$),-1737,-2382
Uncompensated care (\$),1482,556
Total welfare (\$),-2725,-1284
Change vs baseline (\$),--,1440
\end{filecontents*}
\csvreader[tabular = l | c c,
                     table head = {\hline\hline
                         & Baseline
                         & \shortstack{Enhanced \\ subsidies}
                         \\\hline\hline},
                     late after line =
  \\\ifnumequal{\thecsvrow}{2}{\hline}{\ifnumequal{\thecsvrow}{6}{\hline}{}},
                     late after last line = \\\hline\hline]
          {"presentation_exhibits_postVA3/enhanced_welfare_table.csv"}
          {metric = \metric, Baseline = \cB, Enhanced = \cE}
          {\metric & \cB & \cE}
      \end{center}

      \medskip
      \footnotesize
      Notes: The table reports per-capita outcomes by regime, holding the estimated parameters fixed.
  ``Baseline'' is community rating with 2019 premium subsidies and no mandate penalty. The
  ``Enhanced subsidies'' regime departs from the baseline by instead featuring the 2021--2025 enhanced
  premium subsidy schedule. Consumer welfare is the paternalistic (myopia-correcting) measure,
  normalized to zero at the baseline. ``Total welfare'' is social welfare, equal to consumer welfare
  plus insurer profit plus the government budget less uncompensated care costs.
  \end{table}

\subsection{Formalizing uncompensated care} \label{subsec:formalUC}

The literature has typically treated uncompensated care as a friction that undermines formal insurance. Yet it can equally be viewed as a valuable, if informal, form of social insurance, shielding the uninsured from the full cost of medical care. However, its efficiency is plausibly lower than that of formal insurance for (at least) two reasons: (i) uncompensated care may require effort to secure and may be of lower quality, and (ii) it is riskier, as we documented in Section \ref{sec:UC}. 

Here we analyze what would happen if we ``formalized'' uncompensated care by replacing it with a formal government-provided insurance policy that delivers the same average level of protection more efficiently. This policy would be less comprehensive than the policies available in the exchange (i.e., much like catastrophic insurance) but better than the uncompensated care available to uninsured consumers in the baseline. Such improvements would directly raise the welfare of those who are now uninsured but, by making current ACA exchange insurance policies less attractive, could undermine exchange participation, leading to premium increases and thus harming consumers holding exchange insurance.\footnote{Similar concerns arose in late 2018 when the first Trump administration redefined allowable ``short-term limited duration'' health plans from a maximum of 3 months duration to 12 months with extensions up to three years. Critics worried that the availability of these policies would undermine ACA exchange participation. See ``\,`Short-term' Health Insurance? Up to 3 Years Under New Trump Policy,'' \textit{New York Times}, August 1, 2018.} We analyze the welfare effects of improving uncompensated care rather than eliminating it because we and others \citep[cf.][]{einav2023covered} regard elimination as unrealistic.

We formalize uncompensated care through two changes. First, we endow uninsurance with the non-pecuniary benefit $z_{jt}$ that insurance confers. In the 2019 population on which we simulate counterfactuals, $z_{jt}$ has a mean of \$\ZMeanCF\ and a standard deviation of \$\ZSDCF.
Second, we adjust the distribution of the uninsured OOP shock $\xi_{jt}$ for each consumer $j$ such that, conditional on consumer $j$'s utilization level $m_{jt}$ and income $y_{jt}$: (i) mean uninsured OOPs are unchanged and (ii) the variance of OOPs when uninsured equals that of OOPs when insured. We implement these changes by replacing $\xi_{jt}$ with $\xi_{jt}'=A_{jt} + B_{jt}\xi_{jt}$, where the parameters $\{(A_{jt}, B_{jt})\}$ are chosen to ensure conditions (i) and (ii) above hold for each consumer $j$. This change reduces the mean standard deviation of uninsured OOPs conditional on utilization and income from \$\CondSDOOPUnins\ to  \$\CondSDOOPIns. Thus, we model the market as having a free lower-coverage plan (the formal uncompensated care) and a higher-coverage plan that consumers can instead opt to purchase. The premiums for this higher-coverage plan reflect its entire cost, not only the cost of its additional coverage.\footnote{Here we assume that a consumer forgoes the free government-provided insurance if they opt for exchange insurance. An alternative is a \textit{top-up} design, as in the private coverage supplementing Medicare studied by \citet{finkelstein2004interaction}, in which consumers retain the government-provided coverage and pay only for the extra coverage that the exchange plan delivers.  We solve for the equilibrium under this top-up design and find that the market for the extra coverage does not fully unravel. In this equilibrium, \PartFormalUCTopup\% of consumers purchase the extra coverage, and the welfare gain relative to the baseline, \$\TotalWelfFormalUCTopup{} per capita, exceeds the \$\TotalWelfFormalUC{} in Table \ref{tab:formalize_uc}.}

Table~\ref{tab:formalize_uc} reports the effects of this change.  Formalizing uncompensated care in this way leads the exchange to unravel completely, but nonetheless modestly enhances welfare. The exchange collapses due to the enhanced appeal of the now formal lesser insurance, which further limits consumer willingness to pay for exchange insurance. The formalized risk protection and non-pecuniary benefits of uninsurance, however, are of substantial value to consumers: average consumer welfare (per exchange-eligible consumer) rises by \$\ConsWelfFormalUC. The government no longer spends \$\GovBase\ on exchange subsidies but now bears the cost of the formalized coverage. On net, government spending rises by \$\GovIncreaseFormalUC\ per capita, while private uncompensated care costs of \$\UCBase\ are saved.

  Total welfare rises by \$\TotalWelfFormalUC\ per capita, a modest gain.\footnote{Under a welfare measure that respects consumers' myopia, formalizing uncompensated care raises
  consumer welfare by \$\ConsWelfFormalUCNeutral\ and aggregate welfare by \$\TotalWelfFormalUCNeutral\ per capita; see Online Appendix Table \ref{tab:formalize_uc_neutral}.} However, a marginal cost of public funds above \CostOfFundsFormalUC\% would undo this gain, making the overall welfare effect negative.\footnote{This calculation assumes that providers finance uncompensated care without distortion. If doing so instead carried the same excess burden as public funds, for example through higher prices to other payers, the figure would rise to \CostOfFundsFormalUCSymmetric\%.} Furthermore, our welfare calculation treats the non-pecuniary benefit $z_{jt}$ as costless to extend to the uninsured. Whether that is correct depends on what $z_{jt}$ stands for. To the extent that it reflects the hassle and uncertainty of obtaining uncompensated care, formalization could deliver the benefit at little resource cost. To the extent that it instead reflects a  higher quality of medical care received by the insured, conferring it on the formalized system would likely require real resources. The welfare gain of \$\TotalWelfFormalUC{} leaves little room for such costs: a resource cost of providing $z_{jt}$ equal to just \ZCostShareFormalUC\% of its value to consumers would eliminate the gain entirely, even before any excess burden of the public funds required to finance it.

\begin{table}[h!]

\caption{Welfare effects of formalizing uncompensated care}
\label{tab:formalize_uc}

  \begin{center}
              \begin{filecontents*}{presentation_exhibits_postVA3/formaluc_welfare_table.csv}
metric,Baseline,FormalUC
Participation rate (\%),32.5,0.0
Age-25 premium (\$),4401,--
Consumer welfare (\$),0,873
Insurer profit (\$),494,3
Government budget (\$),-1737,-3434
\quad Premium subsidies (\$),-1737,-13
\quad Formal UC (\$),--,-3421
Uncompensated care (\$),1482,--
Total welfare (\$),-2725,-2558
Change vs baseline (\$),--,167
\end{filecontents*}
\csvreader[tabular = l | c c,
             table head = \hline\hline
                  & Baseline & Formal UC  \\\hline\hline,
             late after line = \\%
                 \ifnumequal{\thecsvrow}{3}{\hline}{}%
                 \ifnumequal{\thecsvrow}{4}{\hdashline}{}%
                 \ifnumequal{\thecsvrow}{5}{\hdashline}{}%
                 \ifnumequal{\thecsvrow}{8}{\hdashline}{}%
                 \ifnumequal{\thecsvrow}{9}{\hdashline}{},
             late after last line = \\\hline\hline]
      {presentation_exhibits_postVA3/formaluc_welfare_table.csv}
      {metric = \metric, Baseline = \cBL, FormalUC = \cFU}
      {\metric & \cBL & \cFU}

  \end{center}

\medskip
\footnotesize

Notes: Per-capita outcomes from formalizing uncompensated care, holding estimated parameters fixed. ``Formal UC'' both (i) endows uninsurance with the non-pecuniary benefit of insurance and (ii) sets the uninsured out-of-pocket variance equal to the insured level. Consumer welfare is the paternalistic measure, normalized to zero at the baseline. In the ``Formal UC'' column, the cost of the now-formalized care is counted in the government budget, so there is no uncompensated care cost.
\end{table}

\section{Conclusion}\label{sec:conclusion}

In this paper, we develop and estimate an equilibrium model of exchange insurance markets featuring frictions that rationalize limited uptake of ACA exchange insurance. As a key input to this analysis, we first quantify the extent of uncompensated care and the OOP distributions that uninsured and insured individuals face. Uncompensated care resembles catastrophic insurance, but the protection it provides is much more uncertain than that of exchange insurance. We then use this information as an input into an analysis of insurance choice among individuals who are eligible for the ACA exchanges. 

The primary conclusion of our analysis is that uncompensated care is the largest driver of limited insurance take-up. Uncompensated care plays an even larger role in depressing participation than adverse selection in an insurance market in which risk-based pricing is prohibited. Myopia is present but plays a more modest role. In addition, we find that most individuals have a preference for insurance over and above its pecuniary benefits, a preference that averages \$\ZMeanEst{} per year. This preference likely reflects the hassle of obtaining uncompensated care and the better care that the insured receive.

We also find that premium subsidies at ACA levels have a much larger impact on participation than the pre-2019 ACA mandate penalty: even with the individual mandate in place, the exchange market unravels upon the withdrawal of subsidies. This is due to the profound impact of uncompensated care on
consumers' willingness to pay for exchange insurance. 

We additionally analyze the effects of the enhanced subsidies that were in place from 2021 to 2025, showing that they led to a substantial aggregate welfare increase of \$\TotalWelfEnh\  per exchange-eligible consumer per year. We also examine the potential effects of replacing the current uncompensated care system with government-provided formal insurance that has the same mean coverage level as the current uncompensated care system but provides the certainty and non-pecuniary benefits now only provided by exchange insurance. Doing so unravels the better-coverage ACA exchanges and leads to only a modest aggregate welfare gain of \$\TotalWelfFormalUC{} per consumer per year that would be negated by a marginal cost of public funds above \CostOfFundsFormalUC\% or by a resource cost of providing the non-pecuniary benefit above \ZCostShareFormalUC\% of its value to consumers.

\bibliographystyle{econ}
\addcontentsline{toc}{section}{References}

{\small \setstretch{1.05}
\bibliography{references}}

\end{document}

%% file: presentation_exhibits_postVA3/paper_numbers.tex
\newcommand{\PartBase}{32.5}
\newcommand{\PartBaseRP}{75.3}
\newcommand{\PartNoMyopia}{47.9}
\newcommand{\PartNoUC}{84.1}
\newcommand{\PartNoFrictions}{91.4}

\newcommand{\PartNoFrictionsRP}{98.9}

\newcommand{\PartSubsNoMandate}{32.5}

\newcommand{\PartNoUCSubsNoMandate}{84.1}
\newcommand{\PartNoUCNoPolicy}{33.5}

\newcommand{\PartRPNoPolicy}{56.9}
\newcommand{\EffectMandate}{7.7}
\newcommand{\PartEnh}{67.5}
\newcommand{\PremBase}{4,401}
\newcommand{\PremEnh}{3,359}
\newcommand{\ConsWelfEnh}{926}
\newcommand{\TotalWelfEnh}{1,440}
\newcommand{\RatioEnh}{2.08}

\newcommand{\ConsWelfFormalUC}{873}
\newcommand{\TotalWelfFormalUC}{167}

\newcommand{\GovIncreaseEnh}{645}
\newcommand{\ProfitIncreaseEnh}{234}
\newcommand{\CostOfFundsEnh}{223}
\newcommand{\UCFallEnh}{926}

\newcommand{\GovBase}{1,737}
\newcommand{\UCBase}{1,482}

\newcommand{\GovIncreaseFormalUC}{1,697}
\newcommand{\ZCostShareFormalUC}{6}
\newcommand{\CostOfFundsFormalUC}{10}
\newcommand{\CostOfFundsFormalUCSymmetric}{78}

\newcommand{\CondSDOOPIns}{542}

\newcommand{\CondSDOOPUnins}{834}

\newcommand{\ZMeanCF}{2,601}
\newcommand{\ZSDCF}{1,095}
\newcommand{\ConsWelfEnhNeutral}{761}
\newcommand{\TotalWelfEnhNeutral}{1,276}
\newcommand{\ConsWelfFormalUCNeutral}{812}
\newcommand{\TotalWelfFormalUCNeutral}{106}
\newcommand{\ShareWTPCost}{69.6}

\newcommand{\NCFPanelTwentyTwo}{812}
\newcommand{\NCFPanelTwentyThree}{795}

\newcommand{\PartBaseFloor}{31.3}
\newcommand{\PartNoUCFloor}{81.0}

\newcommand{\NegConsNoUC}{0.001}

\newcommand{\UCPerSubsidyDollarEnh}{1.44}
\newcommand{\NEstSample}{4,857}
\newcommand{\ShareEzeroMin}{0.15}
\newcommand{\ShareEzeroMax}{0.40}
\newcommand{\MyopiaMin}{0.52}
\newcommand{\MyopiaMax}{0.79}
\newcommand{\MandateCoefPct}{18}
\newcommand{\ZMeanEst}{2,003}
\newcommand{\ZSDEst}{1,208}
\newcommand{\VarShareLambda}{38}
\newcommand{\VarShareEzero}{17}
\newcommand{\VarShareEone}{45}

\newcommand{\ShareMultiEligible}{29}
\newcommand{\MandateMedianIncome}{48,878}
\newcommand{\MandatePenaltyAtMedian}{922}
\newcommand{\OOPShareUninsured}{60}
\newcommand{\InsShareExchange}{79}
\newcommand{\PublicShareUninsured}{17}
\newcommand{\OtherShareUninsured}{23}
\newcommand{\StateLocalShareUninsured}{5.0}
\newcommand{\OtherPublicShareUninsured}{8.0}
\newcommand{\OtherFederalShareUninsured}{2.3}
\newcommand{\WorkCompShareUninsured}{1.9}
\newcommand{\OOPShareTopDecileIns}{10}
\newcommand{\OOPShareTopDecileUnins}{12}
\newcommand{\UCCharityShare}{50}
\newcommand{\UCCharityMean}{881}
\newcommand{\UCTrueMean}{882}

\newcommand{\UCCharityMeanPos}{1,734}
\newcommand{\UCTrueMeanPos}{1,716}
\newcommand{\OOPShareUtilDecileOne}{47}
\newcommand{\OOPShareUtilDecileTen}{13}
\newcommand{\ChurnExchExitDec}{18}
\newcommand{\ChurnExchToUninsDec}{8}
\newcommand{\ChurnExchToEmployerDec}{7}

\newcommand{\ChurnUninsToExchDec}{3}
\newcommand{\UCFracMatchNoMyopia}{0.23}

\newcommand{\MandateReturnsUnins}{38.4}

\newcommand{\MandateReturnsNoExempt}{23.9}
\newcommand{\MandateOwedBn}{18.1}
\newcommand{\MandateCollectedBn}{3.1}
\newcommand{\MandateCollectedPct}{17}
\newcommand{\PregShareWomenYoung}{19.9}
\newcommand{\PregShareAnyAddPP}{0.3}
\newcommand{\OOPRatioMeanUnins}{29.5}
\newcommand{\OOPRatioMeanIns}{16.9}

\newcommand{\OOPRatioUninsDecTen}{13.0}
\newcommand{\OOPRatioMeanInsDecOne}{13.7}
\newcommand{\OOPRatioSDInsDecOne}{22.4}
\newcommand{\OOPRatioMeanUninsDecOne}{33.2}
\newcommand{\OOPRatioSDUninsDecOne}{47.7}
\newcommand{\OOPRatioMeanInsDecTen}{10.9}
\newcommand{\OOPRatioSDInsDecTen}{11.9}
\newcommand{\OOPRatioSDUninsDecTen}{23.1}
\newcommand{\TotalWelfFormalUCTopup}{267}
\newcommand{\PartFormalUCTopup}{17.5}

\newcommand{\ShareWTPAboveCap}{31}
\newcommand{\UCCostReportsBn}{40}
\newcommand{\UCTrueAggBn}{46}